\documentclass[envcountsame]{llncs}

\usepackage[T1]{fontenc}
\usepackage{graphicx}

\usepackage{notations}

\usepackage{hyperref}

\usepackage{color}

\hypersetup{
    colorlinks=true,
}

\makeatletter
\newcommand{\labeltext}[2]{%
  \@bsphack
  \csname phantomsection\endcsname 
  \def\@currentlabel{#1}{\label{#2}}%
  \@esphack
}
\makeatother

\usepackage[disable]{todonotes}

\usepackage{mathtools}
\usepackage{stmaryrd}

\usepackage[capitalize]{cleveref}

\usepackage{tikz-cd}
\tikzcdset{row sep/abysmal/.initial=0.1em} 
\usepackage{quiver}

\spnewtheorem{method}[theorem]{Method.}{\bfseries}{}
\crefname{method}{Method}{Methods}

\usepackage{subfiles}

\title{Characterization of free exponential \\ by finitary approximants}

\author{
  Guillaume Geoffroy \inst{1}
  \and Christine Tasson \inst{2}
  \and Aymeric Walch \inst{2}}

\institute{
  Irif, Université Paris Cité.
  \and 
  Fédération ENAC ISAE-SUPAERO ONERA, Université de Toulouse, France.
}

\begin{document}

\maketitle

\begin{abstract} 
  We develop in this paper a proof method to characterize
  when the exponential of a model of Linear Logic is Lafont. 
  We provide many examples of application of our method in web models and in 
  probabilistic models. Some applications are revisits of already known proofs, 
  but some are news: we prove that the category of integrable 
  cones is Lafont, and that the category of Köthe spaces is not.
  We also exhibit the central role played by Taylor expansion in all these
  examples.

\end{abstract}

Linear Logic is a logic created by Girard~\cite{Girard87} 
and whose defining feature is to
bring the notion of linearity to the world of logics and programming languages.
Various attempts at defining categorical semantics of Linear Logic arose in 
late 80s and the 90s. One given by Lafont in his PhD thesis~\cite{Lafont88} 
describes the exponential as the free commutative comonoid.
It turns out that this definition is too restrictive to encompass 
all models of Linear Logic, but is very useful in practice 
to define new models. 
In particular, there is a well known formula~\cite{MelliesTabareauTasson09} 
that can be used 
to build a Lafont exponential as a limit of iterated tensor powers.
Because of that, a recurring question is to ask whether a given 
exponential is Lafont. One method is to use the formula 
of~\cite{MelliesTabareauTasson09} to build the Lafont exponential and 
to check if the two are the same. But this formula requires 
the limit to commute with the tensor product, an assumption
that can fail in some models such as finiteness spaces~\cite{Ehrhard05},
even though they are Lafont~\cite{Tasson09}.
We provide in this paper an alternative characterization 
of Lafont exponentials based on
\emph{Taylor expansion}.

The idea that programs are interpreted by
analytic maps is as old as Linear Logic itself~\cite[Sec.~V.2]{Girard87}.
Ehrhard pushed this correspondence further with the discovery of finiteness 
spaces~\cite{Ehrhard05} and Köthe spaces~\cite{Ehrhard02}, and together 
with Regnier they introduced
the differential 
$\lambda$-calculus~\cite{EhrhardRegnier03} and 
the Taylor expansion of $\lambda$-terms~\cite{EhrhardRegnier08}
as a syntactical counterpart of this observation.
\emph{Differential categories}~\cite{BluteCockettSeely06} were then introduced 
as an axiomatization of the categorical semantics 
of these calculi. 
%
Recent works on \emph{coherent differentiation}~\cite{Ehrhard23-cohdiff}
and \emph{coherent Taylor expansion}~\cite{EhrhardWalch25}
have generalized this axiomatization to a
much wider range of models.
Unlike the free exponential formula of~\cite{MelliesTabareauTasson09}, Taylor expansion 
is not about the decomposition of the object $\bang X$ as a limit of 
iterated powers, but is rather a decomposition of morphisms $\bang X \linarrow Y$
as the infinite sums over their homogeneous polynomial components.

\paragraph*{Contribution.}
Instead of \emph{constructing} a Lafont exponential as in~\cite{MelliesTabareauTasson09}, 
we \emph{characterize} in \cref{thm:finitary-lafont} whether an already defined exponential is Lafont. 
This characterization applies when the exponential is \emph{finitary},
that is, when the morphisms $\dern : \bang X \arrow \tensPow X n$ 
defined in \cref{eq:dern} are jointly monic.  
In our examples, this condition is ensured by the uniqueness of the 
homogeneous components given by Taylor expansion.
These examples consists of two (classes of) models of Linear Logics: web models, 
and integrable cones.
Web models are a wide class of models of Linear 
Logic~\cite{Girard87,Ehrhard02,Ehrhard05,LairdManzonettoMcCuskerPagani13,DanosEhrhard11} 
%
built upon the same ideas: an 
orthogonality relation which can often be described as a double 
gluing construction~\cite{HylandSchalk03}. 
A recent work~\cite{TassonWalch26} introduced a generic
recipe that allows to build web models 
in a principled way.
We use this recipe and prove in \cref{thm:web-lafont} that 
our characterization of Lafont exponentials boils down in all web models 
to a single check that a specific matrix is a morphism. 
We apply this result
to revisit the proof that probabilistic coherences spaces~\cite{CrubilleEPT17} 
and finiteness spaces~\cite{MelliesTabareauTasson09} are Lafont, and we 
prove that the category of Köthe spaces~\cite{Ehrhard02} is not Lafont. 
Our second example is the category of integrable 
cones~\cite{EhrhardGeoffroy25}, which is 
an extension of probabilistic coherence spaces
to continuous probabilities.
We prove in~\cref{thm:lafont:proba} that integrable cones are Lafont, and 
we use this result to prove that the embedding of 
probabilistic coherence spaces into integrable cones preserve the 
exponential.


\paragraph*{Taylor and Lafont.}
There are already various results that hint at a close relationship between Lafont 
exponential and Taylor expansion. 
Every additive category with a Lafont exponential has a differential 
structure~\cite{BluteLWONeil16,Lemay21}, and every partially additive category that is Lafont
has a coherent differentiation~\cite{Ehrhard23-cohdiff} and Taylor 
 expansion~\cite{EhrhardWalch25}.
So one can naturally wonder if Lafont and Taylor are the same.

We answer this question with the negative, since we prove that the category 
of Köthe spaces is not Lafont, even though it features Taylor 
expansion~\cite{TassonWalch26}. We also provide further insights 
on the link between these two notions. 
In our examples, Taylor expansion
is related to a decomposition of the 
free $\bang$-coalgebra $\dig_X : \bang X \arrow \bang \bang X$ 
as a sum over all possible duplications
given by the comonoid $(\bang X, \weak_X, \contr_X)$,
see~\cref{eq:taylor:free:coalgebra}. 
We can use our characterization of Lafont exponential to prove that 
the models we consider are Lafont if and only if \emph{every} 
comonoid $C$ induces a similar coalgebra $C \arrow \bang C$, as stated 
in \cref{prop:web-taylor-comonoid} for web models, and 
in the proof of \cref{thm:lafont:proba} for integrable cones.

%

\paragraph{Structure of the paper.} We provide in \cref{sec:prelim}
preliminary background on Linear Logic and 
partially additive categories. We describe in \cref{sec:web-models}
the recipe of web models introduced in~\cite{TassonWalch26}.
We start our contributions with~\cref{sec:finitary-category}, in which 
we provide our characterization of
Lafont exponentials.
We apply this characterization to web models 
in~\cref{sec:web-model-lafont}, and to 
integrable cones in \cref{sec:probabilistic-models}.

\section{Preliminaries}

\label{sec:prelim}


Given a finite multiset $m$ of size $n$
over a set $A$, we define the set 
$\enum m = \set{(a_1, \ldots, a_n) \in A^{n} \st [a_1, \ldots, a_n] = m}$.
The following result is well known.

\begin{proposition} \label{fact:enum-cardinal}
The set $\enum m$ has cardinal 
$\frac{n!}{m!}$, where $m! = \prod_{a \in A} m(a)!$.
\end{proposition}



\subsection{Permutations and erasure in comonoids}

Let $(\catLL, \sm, 1)$ be a symmetric monoidal category. 
For the sake of conciseness, we will  
assume that $\catLL$ is strict. Let $\smsym_X : X \tens X \arrow X \tens X$ 
be the symmetry. 
Let $\tensPow C n$ be the iterated 
tensor: $\tensPow C 0 = 1$, 
$\tensPow C 1 = C$, $\tensPow C 2 = C \sm C$ and so on.

\begin{proposition} \label{prop:permutation}
For all permutation $\sigma$ of $\interval{1}{n}$, there exists 
a natural transformation
${\permfunc \sigma}_{X_1, \ldots, X_n} : X_1 \tens \cdots \tens X_n 
\arrow X_{\sigma(1)} \tens \cdots \tens X_{\sigma(n)}$.
\end{proposition}

\begin{proof}
Every permutation $\sigma$ is equal to a composition 
$t_{i_k} \circ \cdots \circ t_{i_1}$ 
of transpositions $t_i = (i, i+1)$ of 
adjacent numbers. 
We set
$\permfunc{t_i} = \tensPow{\id}{i-1} 
\sm \smsym \sm \tensPow{\id}{n-i-1}$ and 
$\permfunc{\sigma} = \permfunc{t_{i_1}} \compl \cdots \compl
\permfunc{t_{i_k}}$, as
$\permfunc{\sigma}$ does not depend on the choice of the decomposition by the coherence 
theorem for symmetric monoidal categories~\cite[Chap.~10]{Maclane71}. 
\end{proof}

\begin{definition}
A commutative comonoid in $\cL$ is an object 
$C$ equipped with a family of morphisms 
$\comoncmn[n] : C \arrow \tensPow C n$ such that 
$\comoncmn[1] = \id_C$,
$\comoncmn[k] \compl (\comoncmn[i_1] \sm \cdot \sm \comoncmn[i_k])
= \comoncmn[i_1 + \cdots + i_k]$ and such that 
for all permutation $\sigma$ of $\interval{1}{n}$,
$\permfunc{\sigma} \compl \comoncmn = \comoncmn$.

A morphism of comonoid from $(C_1, (\comoncmn_1)_{n \in \N})$ to 
$(C_2, (\comoncmn_2)_{n \in \N})$ is a morphism 
$f : C_1 \arrow C_2$ such that 
$\comoncmn_2 \compl f = \tensPow f n \compl \comoncmn_1$. 
Let $\catComon{\catLL}$ be the category whose objects are the 
commutative comonoids and whose objects are their morphisms.

All the comonoids we consider in this paper are commutative, so we will 
simply use the word comonoid to designate commutative comonoids.
\end{definition}

\begin{remark}
A comonoid is completely characterized by the data of $\comoncmn[0]$ and $\comoncmn[2]$ 
and their associated commutations. We will often
describe comonoids in that way.
\end{remark}
Let $(C,(\comoncmn)_{n\in \N})$  be a comonoid.
Observe that for all injection 
$\tau : n \arrow p$
there exists a permutation 
$\sigma$ of $\interval{1}{p}$ such that 
$\tau = \sigma \circ \iota$, where 
$\iota : \interval{1}{n} \injection \interval{1}{p}$
is the canonical injection: 
it suffices to set $\sigma(i) = \tau(i)$ 
for $i \in \interval{1}{n}$, and complete $\sigma$ by any 
bijection $\interval{n+1}{p} \arrow \interval{1}{p} 
\setminus \tau(\interval{1}{n})$. 
Let
\begin{equation} \label{eq:comonoid-injection}
  \comonInj{\tau} = 
(\tensPow{\id}{n} \sm \tensPow{(\comoncmn[0])}{p-n}) \compl 
\permfunc{\sigma} : \tensPow C p \arrow \tensPow C n.
\end{equation}
so that for all comonoids $C_1, C_2$ and
for all morphisms $f_1, \ldots, f_p : C_1 \arrow C_2$,
$\comonInj[C_2]{\tau} \compl (f_1 \sm \cdots \sm f_p) 
= (f_{\tau(1)} \sm \cdots \sm f_{\tau(n)}) \compl \comonInj[C_1]{\tau}$.
%



\begin{lemma}\label{lemma:comon-inj} 
  For all injection $\tau$,
  $\comonInj{\tau} \compl \comoncmn[p] = \comoncmn$
\end{lemma}

\begin{proof}
By definition of $\comonInj{\tau}$
and standard properties of symmetric comonoids.
\end{proof}

\subsection{Linear Logic models}

We briefly recall the various definitions of models of Linear Logic. 
We refer to \cite{Mellies09} for more detailed definitions.
Consider $\catLL$ a symmetric monoidal closed 
category.

\begin{definition}\label{def:linear-cat}
$\catLL$ is a linear category if it is equipped with a comonad 
$(\bang, \der, \dig)$, 
with two natural transformations 
$\smbangzero : 1 \arrow \bang 1$ and $\smbangtwo_{X, Y} : 
\bang X \sm \bang Y \arrow \bang(X \sm Y)$ that turns 
$\bang$ into a lax symmetric monoidal functor, as well 
as two natural transformations $\weak_X : \bang X \arrow 1$ and 
$\contr_X : \bang X \arrow \bang X \sm \bang X$ such that 
$(\bang X, \weak_X, \contr_X)$ 
is a commutative comonoid for all object $X$. 
These natural transformations 
must also satisfy additional compatibility conditions that 
we do not recall here.
\end{definition}

It is well known that a linear category with cartesian product is 
the same as a Seely category~\cite{Bierman95}. Concretely, this 
means that whenever a linear cateogry $\cL$ has products
then there exists two isomorphisms 
$\seelyzero : 1 \arrow \bang \top$ and 
$\seelytwo_{X, Y} : \bang X \sm \bang Y \arrow \bang(X \with Y)$
that turns $\bang$ into a strong symmetric monoidal functor
(they also satisfy an additional condition that we do not recall here).

For all $n \in \N$, we denote as $\contrn_X:!X\to\tensPow{!X}{n}$ 
the $n$-ary comultiplication induced by the comonoid 
$(\bang X, \weak_X, \contr_X)$ and we define
\begin{equation} \label{eq:dern} 
  \dern_X : 
\begin{tikzcd}
	{\bang X} & {\tensPow{(\bang X)}{n}} & {\tensPow{X}{n}} 
	\arrow["\contrn", from=1-1, to=1-2]
	\arrow["{\tensPow{\der}{n}}", from=1-2, to=1-3]
\end{tikzcd}.
\end{equation}
Another description of models of LL are given by Lafont categories. 
\begin{definition}[Lafont category, UMP version] \label{def:Lafont-ump} 
  A symmetric monoidal category 
  $\catLL$ is Lafont if for all comonoid 
  $C$, there exists a comonoid 
  ($\bang X, \weak_X, \contr_X)$ 
  and a morphism $\der_X : \bang X \arrow X$ 
  such that for all morphism $f : C \arrow X$, 
  there exists a unique morphism of comonoid
  $\comonProm{f} : C \arrow \bang X$ such that 
  $\der \compl \comonProm{f} = f$.
\end{definition}

In other word, $\catLL$ is Lafont if the obvious forgetful 
functor $\forget : \catComon{\catLL} \arrow \catLL$ has a right adjoint.
It is well known that every Lafont category has a canonical linear 
category structure~\cite{Bierman95}.
Our goal is to prove a converse result: we find a necessary 
and sufficient condition under which a linear 
category is Lafont.

\subsection{Partial commutative monoids (PCMs)} 

\label{sec:pcm}

\subsubsection{PCMs.}
PCMs are an axiomatization of partial sums introduced 
in~\cite{Hines13}. 
%
If $A$ is a countable set and $M$ is a set, an $A$-\emph{indexed family} of 
$M$ is a function $A \arrow M$, written 
$\family{x_a}$.
We consider a set $M$  with a partial function 
$\Sigma$ from indexed families on $M$ to $M$,  called the \emph{sum}.
 An indexed family $\family{x_a}$ is \emph{summable} if it is in the domain of $\Sigma$,
and we write its image as $\sum_{a \in A} x_a$.

\begin{definition} \label{notation:sum-def}
  For any expression
  $e$ and $e'$ involving partial sums, we write 
  $e \sumsub e'$ (or $e' \sumsubinv e$) if whenever $e$ 
  is defined, then $e'$ is also defined 
  and $e = e'$
  We write  $e \sumiff e'$ if $e \sumsub e'$ and $e \sumsubinv e'$.
\end{definition}

\begin{definition}[\cite{Hines13}] 
    \label{def:pcm} 
    \labeltext{(Unary)}{ax:unary}
  \labeltext{(WPA)}{ax:wpa}
  The tuple $(M, \Sigma)$ is a \emph{partial commutative monoid (PCM)} if $M$ 
  is non-empty and if the
  sum $\Sigma$ satisfies the following axioms. 
  
  \ref{ax:unary} Every singleton family 
    $(x_i)_{i \in \set{i}}$ is summable 
    with sum $x$.
  
  \ref{ax:wpa} Weak partition associativity: 
    Let $\family{x_a}$ be an indexed family, $I$ countable, and $\{A_i\}_{i \in I}$ a partition 
    of $A$ in which the $A_i$'s can be empty. 
    Then $\sum_{a \in A} x_a \sumsub 
      \sum_{i \in I} \left(\sum_{a \in A_i} x_a \right)$
      
  A PCM is \emph{strong} if it satisfies 
  the partition associativity axiom \labeltext{(PA)}{ax:pa} \ref{ax:pa},
  where the implication~$\sumsub$ of \ref{ax:wpa} is replaced by an equivalence 
  $\sumiff$. 
  Strong PCMs are often  called $\Sigma$-monoids~\cite{Haghverdi00}.
\end{definition}

\begin{example} \label{ex:pcm}
  \begin{enumerate}
    \item The set $\Rpos$ of positive real numbers 
    with its traditional 
    notion of summability is a strong PCM.
    Its completion $\Rbar = \R \cup \set{\infty}$ is a PCM
    in which the sum is a total function.
  
    \item The set $\R$ of real numbers equipped with absolute 
    summability is a PCM, but is not strong: the family 
    $(1-1, 1-1, \ldots) = (0, 0, \ldots)$ 
    is summable, but the family $(1, -1, 1, -1, \ldots)$ is not.

    \item  For every monoid $(M, +, 0)$, we can define the \emph{finitary PCM} 
    $\finitary M$ generated by $M$ 
    in which a family $\vect x = \family{x_a}$ is summable if 
    $\supp{\vect x} = \set{a \in A \st x_a \neq 0}$ is finite, with 
    sum defined as 
    $\sum_{a \in A} x_a = \sum_{a \in \supp{\vect{x}}} x_a$.
   This PCMs is strong if and only if $M$ is positive ($x+y = 0 \Rightarrow 
    x = y = 0$).

  \end{enumerate}
\end{example}

The neutral element $0$ is not part of the
data, but can be defined as the 
sum over the empty family, which is always defined by 
\ref{ax:wpa}.
%
%
As hinted in \cref{ex:pcm} 
and explained in \cite{Hines13}, strong PCM are positive: 
if $x+y = 0$ then $x = y = 0$.
PCMs on the other hand are not necessarily positive.

\begin{definition} \label{def:preorder-sum} \label{def:additive-domain}
Every PCM has a canonical preorder given by 
$x \leq y$ if there exists $z$ such that $x + z = y$.
An additive domain~\cite{ManesArbib86} is a strong PCM whose
preorder is an order, in which
a family $(x_a)_{a \in A}$ is summable iff
all of its finite subfamilies are summable, and 
in which 
$\sum_{a \in A} x_a = \sup \set{\sum_{a \in F} x_a 
\st F \subseteq A \text{ finite}}$.
\end{definition}

\begin{definition}
A PCM has \emph{total finite sums} if every finite family is summable.
\end{definition}

Among the PCMs described in \cref{ex:pcm}, only
$\Rbar$ is an additive domain.
All the examples defined in \cref{ex:pcm} have total finite sums.
On the other hand, the set $[0, 1]$
in which a family $(x_i)_{i \in I}$ is summable if and only if  
$\sum_{i \in I} x_i \in [0,1]$ is an additive domain, 
but does not have total finite sums.
%
%

We now introduce a PCM analog to the notion of rigs~\cite{Glazek02}
that will serve as the coefficients in 
the web models defined~\cref{sec:web-models}.

\begin{definition}
A Partial Commutative Rig (PCR) is a tuple $(\rig, \Sigma, 1, \cdot)$
where $(\rig, \Sigma)$ is a PCM, and
$(\rig, 1, \cdot)$ is a commutative monoid such that
for all families 
$\family{x_a}$ and $\family<B>[b]{y_b}$ of $\rig$,
$\left(\sum_{a \in A} x_a \right) \cdot \left(\sum_{b \in B} y_b \right)
\sumsub \sum_{a \in A, b \in B} (x_a \cdot y_b)$.
A PCR is strong if its underlying PCM is strong
(they are called $\Sigma$-semirings in~\cite{TsukadaKazuyuki22}).
\end{definition}

\begin{example} \label{ex:pcr} The PCMs given in \cref{ex:pcm} also 
  have a PCR structure.
\begin{enumerate}
\item Both $\R$, $\Rbar$ and $\Rpos$ are PCR with the usual multiplication.
\item Every rig $(\rig, 0, +, 1, \cdot)$
induces a PCR 
$\finitary \rig$ called the \emph{finitary PCR} generated by $\rig$,
whose PCM structure is the finitary PCM induced by $(\rig, +, 0)$.
\end{enumerate}
\end{example}

\subsubsection{PCM-enriched categories}

Let $\catLL$ be a locally small category. 

\begin{definition}[\cite{Hines13}] \label{def:pcm-category}
  The category $\catLL$ is
  PCM-enriched if all its homsets $\catLL(X, Y)$ are PCMs
  and if composition is strongly distributive: for all
$\family<A>[a]{f_a \in \catLL(X, Y)}$ and $\family<B>[b]{g_b \in \catLL(Y, Z)}$,
$\left( \sum_{b \in B} g_b \right) \compl \left( \sum_{a \in A} f_a \right) 
\sumsub  \sum_{(a, b) \in A \times B} (g_b \compl f_a)$.
\end{definition}

Strong distributivity implies
both left and right distributivity:
$\left( \sum_{b \in B} g_b \right) \compl f \sumsub \sum_{b \in B} (g_b \compl f)$
and $g \compl \left( \sum_{a \in A} f_a \right) \sumsub \sum_{a \in A} (g \compl f_a)$.
However, left and
right distributivity do not imply strong 
distributivity, unless the PCM is strong \cite{Hines13}.
As shown in \cite{Hoshino12}, if $\catLL(X, Y)$ is a  
strong PCM for all $X, Y$ then \cref{def:pcm-category}
is a standard categorical enrichment~\cite{Kelly05}.
%
This is still an open question for PCMs~\cite{Hines13}.
%

\begin{definition} \label{def:sum-structure} \label{def:sum-sm}
A symmetric monoidal PCM-enriched 
category is a PCM-enriched category 
equipped with a symmetric monoidal structure 
for which the tensor
$\sm$ is strongly distributive: for all indexed families 
$\family{f_a : X_1 \arrow Y_1}$ and $\family<B>[b]{g_b : X_2 \arrow Y_2}$,
$\left(\sum_{a \in A} f_a \right) \sm \left(\sum_{b \in B} g_b\right) 
\sumsub \sum_{a \in A, b \in B} (f_a \sm g_b)$.
 
\label{def:sum-closure}
  A symmetric monoidal closed PCM-enriched category 
  is a symmetric monoidal PCM-enriched category
  that is closed with regard to its tensor product, 
  and such that for all indexed family $\family{f_a : X \sm Y 
	\arrow Z}$, 
	$\sum_{a \in A} \cur(f_a) 
	\sumiff \cur \left(\sum_{a \in A} f_a \right)$.

  \label{def:sum-product}
 A cartesian PCM-enriched category is 
  a PCM-enriched category with finite products 
  such that for all finite index set $I$
  and for all collection of indexed families 
  $\family{f_a^i \in \catLL(X, Y_i)}$ where $i$ ranges over $I$,
  $\sum_{a \in A} \prodPairing{f_a^i} \sumiff \prodPairing{\sum f_a^i}$
 \end{definition}

\section{Background: Web models}

\label{sec:web-models}

We now describe a recipe for web models 
introduced in~\cite{TassonWalch26}, and we detail 
how the web models we consider in this paper are instances 
of that construction.
%


\subsection{Web models based on strong PCR}

\label{sec:positive-web}

A web model is built from two ingredients: 
(1) let $\rigpos$ be a strong PCR (the generalization to 
other PCMs is done in \cref{sec:negative-web}); and 
(2) let $\ball \subseteq \rigpos$ be \emph{downward closed}:
  if $x \leq y$ and $y \in \ball$ then $x \in \ball$, where $\leq$
  is given in \cref{def:preorder-sum}.
We define from these two ingredients an \emph{orthogonality relation} $x \orthrel y$ on vectors 
and the \emph{orthogonal} of a set
$F \subseteq \vrigpos{X}$ as:
\[ x \orthrel  y \text{ if } \scalarRig{x}{y} \text{ is defined and belongs to } \ball \qquad 
\orth{F} = \{x' \in \vrigpos X \st x \orthrel x'\}. \]
This construction has the usual properties of an orthogonality
construction: $F \subseteq \biorth{F}$, 
$(F \subseteq G) \implies (\orth{G} \subseteq 
\orth{F})$, and $\triorth{F} = \orth{F}$.
Different choices of $\rigpos$ and $\ball$ yield the usual definitions 
of orthogonality in various web models
(see \cref{ex:web-models-positive}).
We now define the object of our web models to 
be sets of vectors that satisfy two properties: an orthogonality property, and 
a covering property. 

\begin{definition} \label{def:covering}
  A set of vectors $F \subseteq \vrigpos{X}$ is a covering
  if for all $a \in \web X$, 
  there exists $x \in F$ such that its $a$ component $x_a$ is invertible.

  \label{def:rigpos-space}
  An $\rigpos$-space
  is a pair $X = (\web X, \points X)$ where 
  $\web{X}$ is a set and $\points X \subseteq \vrigpos{X}$ is a set of vectors 
  such that $\biorth{\points X} = \points X$, and such that 
  both $\points X$ and $\orth{\points X}$ are coverings.
  The dual of an $\rigpos$-space $X$ 
  is the $\rigpos$-space
  $\orth{X} = (\web{X}, \orth{\points X})$.
\end{definition}

\begin{example} \label{ex:web-models-positive}
The web models we will consider in this paper are the following. \begin{itemize}
\item Probabilistic coherence spaces \cite{DanosEhrhard11}: 
take $\rigpos = \Rpos$
and $\ball = [0, 1]$.
\item Finiteness spaces (relational version)~\cite{Ehrhard05}: 
take $\rigpos = \finitary{\set{0, 1}}$ to be the 
finitary PCM induced by the finite boolean rig,
and $\ball = \rigpos$. Then an element 
$x \in \points(X) \subseteq \set{0,1}^{\web X}$ 
can be identified as a subset of $\web X$. These 
subsets are called the \emph{finitary} sets 
in~\cite{Ehrhard05}.
\item Köthe spaces (positive version) \cite{Ehrhard02}: take 
$\rigpos = \Rpos$ and $\ball = \Rpos$.
\end{itemize}
\end{example}

The downward closure of $\ball$ induces the downward closure of 
$\rigpos$-spaces, for the pointwise preorder on $\vrigpos X$ 
induced by the preorder on $\rigpos$.

\begin{lemma} \label{prop:downward-closure}
For all $x, y \in \vrigpos X$
such that $x \leq y$, $y \in \points X \Rightarrow x \in \points X$. 
\end{lemma}

We can now build the web model following 
a standard procedure: we 
first build the tensor product of objects, and we deduce
the morphisms by duality.
For all vectors $x \in \vrigpos{X}$ and $y \in \vrigpos{Y}$,
define $x \sm y \in \rigpos^{\web{X} \times \web{Y}}$  
by $(x \sm y)_{a, b} = x_a y_b$. For all sets $F \subseteq \vrigpos{X}$
and $G \subseteq \vrigpos{Y}$, we set
$F \sm G = \set{x \sm y \st x \in F, y \in G}$.
The \emph{tensor} $X \sm Y$ of two $\rigpos$-spaces
$X$ and $Y$ is given by
$\web{X \sm Y} = \web{X} \times \web{Y}$ 
and $\points{(X \sm Y)} = \biorth{(\points X \sm \points Y)}$.

We now define the $\rigpos$-space 
of linear maps between $\rigpos$-spaces as
$X \linarrow Y = \orth{(X \sm \orth{Y})}$.
Observe that 
  $\points(X \linarrow Y) = \orth{(\points X \sm \points\orth{Y})}$,
  so a matrix $s \in \rig^{\web{X \linarrow Y}}$ belongs 
to $\points(X \linarrow Y)$ if and only if 
$s \orthrel (x \sm y')$ for all $x \in \points X, y' \in \points \orth Y$.  
This characterization of morphisms as matrices that pass the ``tests'' 
$x \tens y'$ is at the backbone of web models, and it turns 
out that this set of tests can be further reduced to 
a simple \emph{predual}. 

\begin{theorem}[Predual characterization] \cite[Thm.~23]{TassonWalch26}.
  \label{thm:predual-characterization}
  Let $X$ and $Y$ be two $\rigpos$-spaces. Let 
  $P \subseteq \vrigpos{X}$ and $Q \subseteq \vrigpos Y$ be two coverings
  such that $\biorth{P} = \points X$ and $\biorth{Q} = \points \orth{Y}$. 
  Then for all $s \in \vrigpos{X \linarrow Y}$, the following are equivalent.
  \begin{enumerate}
      \item $s \in \points{(X \linarrow Y)}$;
      \item $s \in \orth{(P \sm Q)}$;
      \item for all $x \in P$, $s \cdot x$ is defined and belongs to $\points Y$; 
      \label{thm:predual-characterization-3}
      \item for all $y' \in Q$, $\orth s \cdot y'$ is defined and belongs to $\points \orth X$.
    \end{enumerate}
\end{theorem}

In particular, we can check using \cref{thm:predual-characterization-3}
above that for all $s \in \points(X \linarrow Y)$ and $t \in \points(Y \linarrow Z)$,
$t \cdot s$ is well-defined and belongs to 
$\points(X \linarrow Z)$.
Thus, we can define a category $\WEBPOS$ whose objects 
are the $\rigpos$-spaces, whose morphisms
are $\WEBPOS(X, Y) = \points(X \linarrow Y)$, and
whose composition is given by matrix multiplication.
The category $\WEBPOS$ is a model of linear logic (more precisely, 
a Seely category), with structure summarized in \cref{app:web-models}.

\subsection{Web models based on absolute convergence}

\label{sec:negative-web}

We now describe web models based on PCRs that are not strong, but whose 
summability behaves similarly to the absolute convergence 
on real numbers. 

\begin{definition} \label{def:absolute-pcr}
A PCR $\rig$ is absolute
if there exists a strong PCR $\rigpos$ and a function 
$\abs . : \rig \arrow \rigpos$ (called the absolute value) such that \begin{itemize}
\item $\abs{x} = 0$ if and only if $x = 0$;
\item $\abs{.}$ is a monoid morphism for the multiplicative part: 
$\abs{x y} = \abs{x} \abs{y}$ and $\abs{1} = 1$;
\item  Triangle inequality: $\family{x_a}$ is summable in $\rig$ if and 
only if $\family{\abs{x_a}}$ is summable in $\rigpos$, and 
$\abs{\sum_{a \in A} x_a} \leq \sum_{a \in A} \abs{x_a}$.
\end{itemize}
\end{definition}

\begin{example} \label{ex:absolute-pcr}
The PCR of real numbers is absolute, taking $\rigpos = \Rpos$ and 
$\abs{.}$ to be the regular absolute value.
The finitary PCR $\finitary{\rig}$ induced by a rig $\rig$
(\cref{ex:pcr}) is also absolute, taking
$\rigpos = \finitary{\set{0,1}}$ to be the finitary PCR induced by the boolean rig, 
$\abs{0} = 0$, and $\abs{x} = 1$ for $x \neq 0$.
\end{example}

%
The absolute value $\abs{.}$ extends to a function 
$\posfunction : \vrig{X} \arrow \vrigpos{X}$ for all web $\web{X}$,
defined by $\pos{x}_a = \abs{x_a}$ for all $a \in \web{X}$.

\begin{definition} \label{def:module-rig}
For all $\rigpos$-space $X$, let 
$\semimod X = \set{x \in \vrig X \st \pos{x} \in \points X}$.
\end{definition}

By triangle inequality, for all
$s \in \semimod{X \linarrow Y}$ and $t \in \semimod{Y \linarrow Z}$,
$t \cdot s$ is well-defined and 
$\pos{t \cdot s} \leq \pos{t} \cdot \pos{s} \in \points(X \linarrow Z)$.
In particular, $t \cdot s$  belongs to 
$\semimod X$ by downward closure of $\points(X \linarrow Z)$ (\cref{prop:downward-closure}).
We can define that way a category $\WEB$ whose objects are the $\rigpos$-spaces, 
whose morphisms from $X$ to $Y$ are the matrices 
in $\semimod{X \linarrow Y}$, and whose composition is matrix multiplication.
We can also check similarly that $\WEB$ is a model of linear logic, with the 
same structural morphisms as the one described in \cref{app:web-models}.

\begin{example} \label{ex:negative-web}

  \textbf{Finiteness spaces.} Remember from \cref{ex:absolute-pcr} 
  that a finitary PCR $\finitary{\rig}$ is an absolute PCR, taking 
  $\rigpos = \finitary{\set{0, 1}}$ 
  to be the finitary PCR generated by the boolean rig.
  Remember from \cref{ex:web-models-positive} that for all $\finitary{\set{0,1}}$-space $X$, 
  $\points(X)$ can be identified as the set of all the \emph{finitary} subsets of $\web X$.
  Upon that identification,
  we get that $x \in \semimod X$ if and only if 
  $\supp x = \set{a \in \web X \st x_a \neq 0}$ is finitary.
  We recover that way the category of modules over a 
  finiteness space~\cite[Sec.~4]{Ehrhard05} as an instance of
  \cref{def:module-rig}.
  
  \textbf{Köthe spaces.} As explained in~\cite[Ex.~29]{TassonWalch26}, 
  the category of Köthe spaces defined in~\cite{Ehrhard02} 
  coincides with the category $\WEB[\R]$ given by 
  \cref{def:module-rig}.
\end{example}

\subsection{Summability in web models}

\label{sec:summability-web}

As shown in \cite[Sec.~4, Sec.~7]{TassonWalch26},
both the web models $\WEBPOS$ based on strong PCMs and the 
web models $\WEB$ based on absolute PCMs are PCM
categories that satisfy \cref{def:sum-structure}.
Their PCM structures are defined as follows.

\begin{definition} \label{def:summability-web}
Let $X$ be an $\rigpos$-space. 
A family $(x^i)_{i \in I}$ of $\points(X)$ is summable
 if the pointwise sum $\left(\sum_{i \in I} x^i\right)_a = 
 \sum_{i \in I} x^i_a$ 
 is defined and belong to $\points(X)$. 
 The PCM structure of $\WEBPOS(X, Y)$ 
is then given by the sum in $\points(X \linarrow Y)$.

 Let $\rig$ be an absolute PCM with absolute value in $\rigpos$, 
  and let $X$ be an $\rigpos$-space.
  A family $(x^i)_{i \in I}$ of $\semimod X$ is summable
  if $(\pos{x^i})_{i \in I}$ is summable in $\points X$, and
  their sum is then defined as the pointwise sum
  (which is well-defined by
  triangle inequality, and belongs to $\semimod{X}$ by downward closure
  of $\points{X}$).
  The PCM structure of $\WEB(X, Y)$
 is then given by the sum in $\semimod{X \linarrow Y}$.
\end{definition}

\section{Finitary categories}

\label{sec:finitary-category}

We now move on to our characterization of Lafont categories
amongst linear categories that 
satisfy a \emph{finitary} assumption.
Remember the morphism $\dern : \bang X \arrow \tensPow X n$ that we defined 
in \cref{eq:dern}.
%

\begin{definition} \label{def:finitary}
A linear category $\catLL$ is \emph{finitary} if for all $k \in \N^*$, 
the $\N^k$-indexed collection of morphisms
$\dern[i_1] \tens \cdots \tens \dern[i_k] : \tensPow{\bang X}{k} 
\arrow \tensPow{X}{i_1 + \cdots + i_k}$ 
is jointly monic.
\end{definition}
Notice that taking $k=1$ in this definition implies that 
in any finitary linear category, the collection $(\dern)_{n\in\N}$
is jointly monic. 
Under some conditions, the reverse holds. The proof can be found in 
\cref{app:easy-finitary}.
\begin{proposition}\label{prop:dern-jmonic}
Let $\catLL$ be a Seely category that is PCM-enriched, with PCM-enrichement compatible with 
the monoidal product and the cartesian product. 
If $(\dern)_{n\in\N}$
is jointly monic, then $\catLL$ is finitary.
\end{proposition}

This joint monicity provides a very convenient way to characterize 
the morphism of comonoids given in \Cref{def:Lafont-ump}, whenever it exists.

\begin{lemma} \label{lemma:comonoid-morphism-char}
Assume that $\cL$ is finitary. Let $(C, (\comoncmn)_{n \in \N})$ be a comonoid and 
let $f : C \arrow X$ and 
$\comonProm{f} : C \arrow \bang X$. The following are equivalent. \begin{enumerate}
  \item $\comonProm{f}$ is a comonoid morphism and $\der_X \compl \comonProm f 
  = f$.
  \item $\forall n \in \N$, $\dern_X \compl \comonProm f 
  = \tensPow{f}{n} \compl \comoncmn$.
\end{enumerate}
\end{lemma}

The proof can be found in \cref{app:comonoid-morphism-char}.
This provides a rather convenient characterization of finitary linear categories 
whose exponential is Lafont.

\begin{theorem} \label{thm:finitary-lafont}
Let $\catLL$ be a finitary linear category.
The following are equivalent. \begin{enumerate}
  \item $\catLL$ is Lafont.
  \item For all comonoid $(C,(\comoncmn)_{n \in \N})$ and $f : C \arrow X$, 
  there exists a (necessarily unique) morphism 
  $\comonProm{f} : C \arrow \bang X$ such that 
  $\forall n\in \N\ \dern_X \compl \comonProm{f} = \tensPow f {n} \compl \comoncmn$.
  \item For all comonoid $(C,(\comoncmn)_{n \in \N})$, 
  there exists a (necessarily unique) morphism 
  $\comonProm{\id_C} : C \arrow \bang C$ such that 
  $\forall n \in \N\ \dern_C \compl \comonProm{\id_C} = \comoncmn$.
\end{enumerate}
\end{theorem}

\begin{proof}
The equivalence $1 \Leftrightarrow 2$ is an immediate consequence of 
the UMP definition of Lafont categories (see \Cref{def:Lafont-ump}) and
of \Cref{lemma:comonoid-morphism-char}. 
The implication $2 \Rightarrow 3$ is 
tautological. 
We prove the implication $3 \Rightarrow 2$ in \cref{app:finitary-lafont}. 
\end{proof} 

\begin{remark}
  The implication $3 \Rightarrow 2$ above 
  means that the universal property of Lafont categories simply need (in 
  the finitary case) to be proved on the identity. This is a consequence 
  of the joint monicity of the $\dern$ and is \emph{by no mean}
  a standard property of universal objects.
\end{remark}

This characterization is very convenient, because $\comonProm{\id_C}$ is fully
characterized by the joint monicity of the $\dern$. Thus, 
proving that $\catLL$ is Lafont boils down to a simple guess check. 
Guessing the value of $\comonProm{\id_C}$ is usually quite easy. 
The hard part is to check that this is actually a morphism in the category.


\section{Application to web models}

\label{sec:web-model-lafont}

We now apply our characterization of Lafont finitary
categories given in \cref{thm:finitary-lafont} to the web models 
introduced in \cref{sec:web-models}.
We explain how this characterization 
hides a key argument 
based on Taylor expansion. 
We then develop three examples: 
finiteness spaces, Köthe spaces, and 
probabilistic coherent spaces.


  

\subsection{Web models are finitary} \label{sec:web-models-finitary}

All web models have the same $\dern_C$ described in \cref{fig:web-ll}.
As such, the ``guess and check'' method provided in~\Cref{thm:finitary-lafont} 
becomes a simple ``check''.

\begin{remark} \label{rem:only-for-strong-pcr} 
  For the sake of conciseness we only prove 
  our results for web models based on strong PCRs. All these results
  carry to web models based on absolute PCRs, using the triangle identity 
  to ensure that the sums are well-defined.
\end{remark}

\begin{theorem} \label{thm:web-lafont}
$\WEB$ is finitary. Furthermore, $\WEB$ is Lafont if and only 
if for all comonoid
$(C, (\comoncmn)_{n \in \N})$, the matrix
$\comonProm{\id_C} \in \rig^{\web{C \linarrow \bang C}}$ given by
\begin{equation} \label{eq:lafont-web}
  (\comonProm{\id_C})_{c, [c_1, \ldots, c_n]} 
  = \comoncmn[n]_{c, (c_1, \ldots, c_n)}
\end{equation}
belongs to $\points(C \linarrow \bang C)$. This matrix is well-defined by 
symmetry of $C$.
\end{theorem}

\begin{proof}
We can easily check that 
$(\dern_X)_{m, (a_1, \ldots, a_n)} 
= \kronecker m {[a_1, \ldots, a_n]}$.
Thus, for all morphism $f \in \points(X \linarrow \bang Y)$, 
$(\dern_Y \compl f)_{a, (b_1, \ldots, b_n)}
= f_{a, [b_1, \ldots, b_n]}$.
It immediately follows that the $\dern$ are jointly monic
and thus $\WEB$ is finitary by \cref{prop:dern-jmonic}.
It follows by definition of $\dern$ that the morphism  $\comonProm{\id_C}$
given in \Cref{thm:finitary-lafont} must satisfy
\Cref{eq:lafont-web}, whenever it exists.
\end{proof}

By predual characterization (\cref{thm:predual-characterization}),
$\comonProm{\id_C} 
\in \points(C \linarrow \bang C)$ 
if and only 
if for all $x \in \points(C)$,
$\comonProm{\id_C} \cdot x$ is defined and belongs to $\points(\bang C)$.
But $\comonProm{\id_C} \cdot x$ is always defined, since
$(\comonProm{\id_C} \cdot x)_{[c_1, \ldots, c_n]}
  = \sum_{c \in \web C} \comoncmn_{c, (c_1, \ldots, c_n)} x_c 
  \sumiff (\comoncmn \cdot x)_{(c_1, \ldots, c_n)}$.
Thus,~\Cref{cor:web-lafont} below holds. 

\begin{corollary} \label{cor:web-lafont}
  The category $\WEB$ is Lafont if and only if for all comonoid 
  $(C, (\comoncmn)_{n \in \N})$ and for all $x \in \points(C)$, 
  the vector $\comonProm{x} \in \rig^{\web{\bang C}}$ defined by 
  $(x^+)_{[c_1, \ldots, c_n]} 
  = (\comoncmn \cdot x)_{(c_1, \ldots, c_n)} 
  = \sum_{c \in \web C} \comoncmn_{c, (c_1, \ldots, c_n)} x_c$
  belongs to $\points(\bang C)$.
\end{corollary}

\subsection{The identity is an analytic function}

\label{sec:web-taylor}

Before moving to the concrete examples, we provide an alternative way of 
understanding \cref{thm:web-lafont} as some kind of 
\emph{Taylor expansion}.
We assume in this section that $\rig$ 
is rational, 
in the sense of \cref{def:pcr-rational} below.

\begin{definition} \label{def:pcr-rational}
A PCR $\rig$ is \emph{rationnal} if 
  (1) for all $n \in \N^*$, the sum $\sum_{k=1}^n 1$ is defined (we write this sum 
  $n$, by abuse of notation) and (2) 
  for all $n \in \N^*$, $n$ has a multiplicative inverse, that 
  we write $\frac{1}{n}$.
\end{definition} 
That way we can define for all object $X$ and all $n$ a matrix 
$\homln_X \in \rig^{\web{\tensPow X n \linarrow \bang X}}$ by
\begin{equation}\label{eq:homln}
(\homln_X)_{(a_1, \ldots, a_n), m} = \kronecker m {[a_1, \ldots, a_n]} 
  \frac{m!}{n!}
\end{equation}
This matrix can be seen as some kind of degree $n$ homogeneous component,
and behaves nicely on inputs of shape 
$\tensPow x n$. Indeed, observe that for all multiset $m$ of size $n$,
we have by \Cref{fact:enum-cardinal} that
\begin{equation} \label{eq:homogenous-pcoh}
  (\homln_X \cdot \tensPow x n)_m
= \frac{m!}{n!} \smashQuad{\sum_{(a_1, \ldots, a_n \in \enum m)}} x_{a_1} \cdots x_{a_n}
= x^m = \prom x_m.
\end{equation}
Thus, $\homln_X$ sends a homogeneous vector 
$\tensPow x n$ to the $n$-ary component of the promotion 
$\prom x$. 
This might suggest that $\homln_X$ 
is a morphism, but this is not always the case.
The caveat is that $\homln_X$ does not behave as well on 
non-homogenous inputs.

\begin{example}[Probabilistic coherence spaces] \label{ex:hnotamorphism}
  Consider $\bool = 1 \oplus 1$, so that 
  $\web{\bool} = \set{\true, \false}$ and 
  $\Pcohp{\bool} = \set{(x_{\true}, x_{\false}) \st x_t + x_f \leq 1}$.
  Notice that $e_{\true}\otimes e_{\false} = e_{\true,\false}$ and 
  $\homln[2]_{\bool}\cdot (e_{\true}\otimes e_{\false}) = \tfrac{1}{2} e_{[\true,\false]}$.
  We can easily check that $4 e_{[\true,\false]}\in \orth{\Pcohp{!\bool}}$, and since 
  $\scalar{\homln[2]_{\bool}\cdot (e_{\true}\otimes e_{\false}) }{4 e_{[\true,\false]}}=2$
  we conclude that $\homln[2]_{\bool}\cdot (e_{\true}\otimes e_{\false}) \notin \Pcohp{!\bool}$
  and thus $\homln[2]_{\bool}$ is not a morphism by \cref{thm:predual-characterization}.
  In fact, $\homln_X$ is only a morphism in $\PCOH$ up to the multiplicative constant
  $\frac{n!}{n^n} \leq 1$, as detailed in \cref{sec:acones}
  for the category of integrable cones.
\end{example}

\begin{example}[Web models with sums] \label{ex:hisamorphism}
  On the other hand, assume in this example 
  that $\WEB$ is a web model with total finite sums, that is,
  for all object $X$ and $x_1, \ldots, x_n \in \points(X)$,
  $x_1+ \cdots + x_n \in \points(X)$.
  This assumption includes the category of finiteness spaces and of Köthe spaces.
  Then,
  $\homln \cdot (x_1 \tens \cdots \tens x_n) 
  \leq \homln \cdot \tensPow{(\sum_{i=1}^n x_i)}{n}$. But
  $\homln \cdot \tensPow{(\sum_{i=1}^n x_i)}{n} \in \points(\bang X)$
  by \cref{eq:homogenous-pcoh}, 
  so by downward closure of $\points(\bang X)$, 
  $\homln \cdot (x_1 \tens \cdots \tens x_n) \in \points(\bang X)$
  and thus $\homln \in \points(\tensPow X n \linarrow \bang X)$.  
\end{example}

  It is well known that finiteness spaces and Köthe spaces 
  are differential categories. In that case, $\homln = \frac{1}{n!} d^n$, where 
  $d^n$ is the $n$-th derivative at zero induced by the differential category 
  structure (see~\cite[Sec.~9.4]{EhrhardWalch25} for a description of $d^n$
  in the weighted relational model, the one of finiteness spaces and Köthe 
  spaces is the same).
  This $n$-th derivative plays a crucial role, as it allows
  us to extract from any morphisms their $n$-th homogeneous component
  As we shall see now, $\homln$ always plays a similar role, 
  even though it is not a morphism in all models.

\begin{proposition} \label{prop:web-taylor}
For all object $X$ and $n \in \N$, the matrix multiplication 
$\homln_X \cdot \dern_X$ is defined and is a morphism 
$\bang X \arrow \bang X$ (even though this multiplication is not a 
composition in $\WEB$, since $\homln$ is not always a morphism 
as explained in \cref{ex:hnotamorphism}).
Furthermore,
$\sum_{n \in \N} \homln_X \cdot \dern_X= \id_{\bang X}$.
\end{proposition}

\begin{proof}
  As easily checked, for all $m, m' \in \mfin{\web X}$, if 
  $\size{m} = \size{m'} = n$ then 
  \[ (\homln_X \cdot \dern_X)_{m, m'} = \frac{m'!}{n!} 
  \smashQuad{\sum_{a_1, \ldots, a_n}} \kronecker{m'}{[a_1, \ldots, a_n]}
  \kronecker{m}{[a_1, \ldots, a_n]}
  = \kronecker{m}{m'} \tag*{by \cref{fact:enum-cardinal}} \]
  and $(\homln_X \cdot \dern_X)_{m, m'} = 0$ otherwise.
  In particular, for all $m, m' \in \mfin(\web X)$,
  $\sum_{n \in \N} (\homln_X \cdot \dern_X)_{m, m'}$ is defined by \ref{ax:unary} and 
  is equal to $\kronecker m {m'}$. 
  Thus, $\sum_{n \in \N} \homln_X \cdot \dern_X$ is defined and is equal to 
  $\id_{\bang X}$.
\end{proof}

That way, we can decompose 
all morphism $f \in \WEB(\bang X, Y)$ as a sum
$f = f \compl \id_{\bang X} = f \compl \big( \sum_{n \in \N} \homln \cdot \dern \big) 
\sumsub \sum_{n \in \N} (f \compl (\homln \cdot \dern))$
which can be seen as some kind of Taylor expansion of $f$.
It also follows from \cref{prop:web-taylor} that
\begin{equation} \label{eq:taylor:free:coalgebra}
  \dig_X = \id_{\bang \bang X} \compl \dig_X 
\sumsub \sum_{n \in \N} (\homln_{\bang X} \cdot \dern_{\bang X} \compl \dig_X) 
= \sum_{n \in \N} (\homln_{\bang X} \cdot \contrn_X),
\end{equation}
so the Taylor formula implies
that the free $\bang$-coalgebra $\dig_X$ can be built from 
the comonoid $(\bang X, \weak_X, \contr_X)$ as the sum over all possible
duplications.
It turns out that $\WEB$ is free if and only if 
this construction generalizes to all comonoids.

\begin{proposition} \label{prop:web-taylor-comonoid}
  For all comonoid $(C, (\comoncmn)_{n \in \N})$ and for all $n\in\N$, 
  the matrix multiplication $\homln_X\cdot\comoncmn$ is defined.
  The pointwise sum of these matrices is also defined and
  $\sum_{n \in \N} \homln \cdot \comoncmn = \comonProm{\id_C}$. Note that this is a 
  morphism in $\WEB(C, \bang C)$ if and only if $\WEB$ is free, as stated in \cref{thm:web-lafont}.
\end{proposition}
\begin{proof}
We defined $\homln_X$ in such a way that for all comonoid 
$(C, (\comoncmn)_{n \in \N})$,
the matrix multiplication 
$\homln_C \cdot \comoncmn$ is given by
\begin{align*} 
  (\homln_C \cdot \comoncmn)_{a, m}
&= \frac{m!}{n!}
  \smashQuad{\sum_{(a_1, \ldots, a_n) \in \enum{m}}} 
    \comoncmn_{a, (a_1, \ldots, a_n)} \tag*{by definition} \\
&= \frac{m!}{n!}
  \smashQuad{\sum_{(a_1, \ldots, a_n) \in \enum{m}}} 
  \comoncmn_{a, (a_1', \ldots, a_n')} \tag*{for any $(a_1', \ldots, a_n') 
  \in \enum m$}\\
&= \comoncmn_{a, (a_1', \ldots, a_n')} \tag*{by \Cref{fact:enum-cardinal}}
\end{align*}
\end{proof}

\begin{method} \label{sec:web-lafont-method} 
To summarize, by \cref{thm:web-lafont,prop:web-taylor-comonoid} a 
web model is Lafont if and only the sum $\sum_{n \in \N} \homln\cdot\comoncmn$ 
is a morphism. Proving that it is a morphism then boils down to two 
key ingredients.
\begin{enumerate}
  \item We first need to prove that for all $N$ finite, 
  $\sum_{n = 0}^N \homln\cdot\comoncmn$ is a morphism in $\WEB(C, \bang C)$.
  This is immediate in finiteness and Köthe spaces (see \cref{ex:hisamorphism}), but 
  hard to prove in probabilistic coherence spaces (see \cref{sec:pcoh}).

  \item We then need to prove that the sum $\sum_{n \in \N} \homln\cdot\comoncmn$ 
  is defined in $\WEB(C, \bang C)$.
  This is immediate in probabilistic coherence spaces (\cref{sec:pcoh}),  
  tricky in finiteness spaces (\cref{sec:finiteness-spaces}), and 
  not true in Kothe spaces (\cref{sec:kothe-spaces}).
\end{enumerate}
\end{method}

\subsection{Probabilistic coherence spaces are Lafont}

\label{sec:pcoh}

The category $\PCOH$ of 
probabilistic coherences spaces is a web model (see~\Cref{ex:web-models-positive}) 
that provide a semantics for discrete probabilistic languages.
$\PCOH$ has already been proved to be 
Lafont~\cite{CrubilleEhrhardPaganiTasson17},
using the exponential formula  of~\cite{MelliesTabareauTasson09}. 
We now describe an alternative proof.

\begin{theorem}
$\PCOH$ is a Lafont category.
\end{theorem}

\begin{proof}
We prove this result using the proof method described in 
\cref{sec:web-lafont-method}. The tricky part is to prove 
that $\sum_{n = 0}^N \homln\cdot\comoncmn$ is a morphism.
We refer the reader to \cref{sec:acones} for this proof,
because the proof in probabilistic coherence 
spaces completely mirrors the proof
that integrable cones are Lafont.
The second step follows immediately, because
probabilistic coherence spaces 
are closed under limits of increasing sequences~\cite[Sec.~1.3]{DanosEhrhard11}
and thus the PCM structure of $\PCOH$ is an additive 
domain (see \cref{def:additive-domain}). 
\end{proof}

\subsection{Finiteness spaces are Lafont}

\label{sec:finiteness-spaces}

Finiteness spaces~\cite{Ehrhard05} are a web models of linear logic 
(see \cref{ex:negative-web})
that have been proved to be Lafont in Tasson's phd thesis~\cite{Tasson09}, even 
though the free exponential formula of~\cite{MelliesTabareauTasson09} 
fails.
We revisit this proof with the tools developed in this paper, 
and we stress the implicit role played by Taylor expansion.

As we already explained in \cref{sec:web-lafont-method}, it suffices 
to prove that for all comonoid 
$(C, (\comoncmn)_{n \in \N})$,
$\sum_{n \in \N} \homln \cdot \comoncmn$
is a morphism $\bang C \arrow \bang C$.
Since finiteness spaces have total finite sums, 
$\homln$ is a morphism (see \cref{ex:hisamorphism}),
so the matrix multiplication 
$\homln \cdot \comoncmn$ is just composition, 
and $\sum_{n=0}^N \homln \compl \comoncmn$ is 
a morphism for all $N \in \N$.
However, we cannot conclude that $\sum_{n \in \N} \homln \cdot \comoncmn$ 
is a morphism, because unlike probabilistic coherence spaces, the 
sum in finiteness spaces is \emph{not} an additive domain.
The key of the proof is to find a uniform bound on the 
$\homln \compl \comoncmn$ to ensure the convergence of this sum. We
will use the following characterization of the tensor product and the exponential.
\begin{lemma}[\protect{\cite[Lem.~2, 4]{Ehrhard05}}]\label{lemma:fin:charac}
  For all relational finiteness spaces $X$ and $X'$
  (see \cref{ex:web-models-positive}),
  \begin{itemize}
    \item $u\in\points(X\otimes X')$ iff $u \subseteq\web X\times\web{X'}$ and 
    $\pi_1(u)\in \points(X)$ and $\pi_2(u)\in\points(X')$.
    \item $U\in\points(!X)$ iff $U\subseteq \Mfin{\web X}$  and 
    $\pi_{\web{X}}(U)=\bigcup_{m\in U} \{a \mid m(a)\neq 0\}\in\points(X)$.
  \end{itemize}
\end{lemma}

\begin{theorem}\label{prop:fin:lafont}
  Finiteness spaces are Lafont.
\end{theorem}

\begin{proof} 
  By \cref{cor:web-lafont}, it suffices to prove that for all
  $x\in\semimod{X}$, $\comonProm{x} = \sum_{n \in \N} (\homln \compl \comoncmn \cdot x)$
  is in $\semimod{\bang X}$, that is, $\supp{\comonProm{x}} \in \points(\bang X)$.
  Observe that 
  $\supp{\comonProm{x}} \subseteq \bigcup_{n \in \N} \homln \compl \comoncmn \cdot \supp{x}$
  by triangle inequality.
  The key of the proof is then to find a uniform bound on the 
  $\homln \compl \comoncmn \cdot \supp{x}$, using the two following lemmas.

  \begin{lemma} \label{lemma:piC_union}
    $\pi_C (\homln\circ \comoncmn \cdot \supp{x}) = 
    \bigcup_{i=1}^n \pi_i(\comoncmn \cdot \supp{x})$.
  \end{lemma}

  \begin{lemma} \label{lemma:uniform-bound}
    By commutativity of $C$, $\forall i,\ \pi_i(\comoncmn \cdot \supp{x}) = \pi_1(\comoncmn[2]\cdot \supp{x})$.
  \end{lemma}

  It follows from these two lemmas (that we prove in \cref{app:fin:lafont}) that 
  \[ \pi_C \Big(\bigcup_{n \in \N} \ \homln \circ \comoncmn \cdot \supp{x}\Big) 
  = \bigcup_{i=1}^n \pi_i(\comoncmn \cdot \supp{x}) 
  = \pi_1(\comoncmn[2]\cdot \supp{x}). \]
  Since $\comoncmn[2]$ is a morphism $C \arrow \tensPow{C}{2}$, 
  $\comoncmn[2] \cdot \supp{x} \in \points(C \tens C)$ and thus 
  $\pi_1(\comoncmn[2]\cdot \supp{x}) \in\points(C)$ by \cref{lemma:fin:charac}.
  It follows that $\cup_{n \in \N} \ \homln \circ \comoncmn \cdot \supp{x} \in \points(\bang C)$ 
  by \cref{lemma:fin:charac}.  We conclude that $\supp{\comonProm x} \in \points(\bang C)$ 
  by downward closure of $\points(\bang C)$.
\end{proof}

\subsection{Köthe spaces are not Lafont}

\label{sec:kothe-spaces}


\begin{theorem} \label{thm:Kothe-not-lafont}
  The category of positive Köthe spaces defined in \cref{ex:web-models-positive} and the 
  category of Köthe space defined in \cref{ex:negative-web} are not Lafont.
\end{theorem}

For the sake of conciseness, we do the proof only for positive Köthe spaces. 
This proof generalizes to general Köthe spaces, 
as explained in \cref{rem:only-for-strong-pcr}.

\begin{proof}
It suffices to find a comonoid that does not satisfy the conditions 
of \Cref{cor:web-lafont}.
Consider the object
$\kComon = \withFam<\N>{1}$ for which $\points(\kComon)
= \Rpos^{\N}$.
The monoid $(\N, +, 0)$ induces two matrices $\kComoncu \in \Rpos^{\web{\kComon \linarrow 1}}$ 
and $\kComoncm \in \Rpos^{\web{\kComon \linarrow \kComon \tens \kComon}}$,
\[\kComoncu_{i, *} = \kronecker i 0 \quad \text{and} \quad 
  \kComoncm_{i, (i_1, i_2)} = \kronecker {i}{i_1 + i_2}, \]

\begin{lemma}\label{lem:kothe-comonoid} 
  $\kComoncu$ belongs to $\points(C \linarrow 1)$, 
  $\kComoncm$ belongs to $\points(C \linarrow C \tens C)$, 
  and thus $(C, \kComoncu, \kComoncm)$ is a commutative commonoid.
\end{lemma}

The proof is in \cref{app:kothe-not-lafont}.
  It follows by a direct computation that the iterated comultiplication 
  $\kComoncmn : \kComon \arrow \tensPow {(\kComon)} n$ is given by
  $\kComoncmn_{(i, (i_1,\ldots,i_n))}= \delta_i^{i_1+\ldots+i_n}$.
  Then, for all $x\in\points(\kComon)$, the vector $\comonProm{x}$
  given by \Cref{cor:web-lafont} has coordinates equal to
  $(\comonProm{x})_{[i_1,\ldots,i_n]} = \sum_i \kComoncmn_{i,(i_1,\ldots,i_n)}x_i
    =x_{i_1+\ldots +i_n}$.
  
  \begin{lemma} \label{lemma:xprom-is-bad}
    The vector $x_i = i !$ belongs to $\points(C)$, but
    $\comonProm{x} \notin \points(\bang C)$.
  \end{lemma}

  The proof is in \cref{app:kothe-not-lafont}. Its key argument 
  is that the vector $\comonProm{x}$ given by 
  $(\comonProm{x})_{[i_1,\ldots,i_n]} 
  = x_{i_1 + \cdots + i_n}$ is much bigger than 
  $(x^!)_{[i_1,\ldots,i_n]} =x_{i_1}\cdots x_{i_n}$. Thus,
  $\comonProm{x}$ increases way too quickly
  to be captured by the biorthogonal of mere promotions.
  We conclude by \cref{lemma:xprom-is-bad,cor:web-lafont}
  that $\KOTHE$ is not Lafont.
\end{proof}

\section{Application to probabilistic models}

\label{sec:probabilistic-models}

%
Integrable cones are a model of Linear Logic introduced in~\cite{EhrhardGeoffroy25}
that embeds both measurable spaces and probabilistic coherence spaces. Moreover, integrable cones 
are a conservative extension of probabilistic coherent spaces when equipped with stable~\cite{Crubille18} 
or analytic functions~\cite{EhrhardGeoffroy25}. 
We prove in this section that the category of integrable 
cones is Lafont.
All the definition and results on integrable cones can be found in~\cite{EhrhardGeoffroy25}, 
except for the proof that, equipped with analytic functions, they are 
finitary and Lafont~(see~\cref{thm:lafont:proba}). 
As we already hinted in \cref{sec:pcoh}, this proof 
applies to both integrable cones and to 
probabilistic coherence spaces, 
and relies on our notion of finitary category 
(see~\cref{sec:finitary-category}) rather than the exponential formula 
of~\cite{MelliesTabareauTasson09}. 
We use a condensed but equivalent formulation of integrable cones that underlines the connection with quasi-Borel spaces \cite{HeunenKammarStatonYang17}.

\subsection{Integrable cones and integrable morphisms}\label{sec:icones}

\begin{definition}[Integrable pre-cone]
An \emph{integrable pre-cone} is a non-empty set $C$ equip\-ped with a set $\test_C \subseteq \SET(C \times \Real, \Rpos)$ with the following properties:
\begin{itemize}
    \item for all $m \in \test_C$ and all $x \in C$, the map $(r \mapsto m(x,r)) : \Real \to \Rpos$ is measurable and bounded;
    \item for all $m \in \test_C$ and all measurable maps $\varphi : \Real \to \Real$, the map $(x,r) \mapsto m(x, \varphi(r))$ is in $\test_C$;
    \item for all $x, y \in C$, if $m(x,r) = m(y,r)$ for all $m \in \test_C$ and 
    $r \in \Real$, then $x = y$.
\end{itemize}
\end{definition}

For all integrable pre-cone $C$ and $x \in C$, 
we define the norm of $x$ as 
$\norm{x} = \sup_{m \in \test_C,r\in \Real} m(x,r)$.
 We call the set $\{x \in C;~ \norm{x} \leq 1\}$ the \emph{unit ball} of $C$ 
 and denote it by $\coneball{C}$.

Given an integrable pre-cone $C$, we define a set $M_C \subseteq \SET(\Real, C)$ as follows: a map $\alpha : \Real \to C$ is in $M_C$ if and only if for all $m \in \test_C$, the map $((s,r) \mapsto m(\alpha(s),r)) : \R \times \R \to \R$ is measurable. One can check that $(C, M_C)$ is a quasi-Borel space \cite{HeunenKammarStatonYang17}.

Recall that a measure on $\Real$ (or any measurable space) is called \emph{s-finite} if it can be written as a countable sum of finite measures.

Let $C$ be an integrable pre-cone, $\mu$ an s-finite measure on $\Real$, and $\alpha \in M_C$. There exists at most one $x \in C$ such that for all $m \in \test_C$ and all $r \in \R$, $\int m(\alpha(s),r)\,\mu(ds) = m(x,r)$. If it exists, this $x$ will be denoted by $\int \alpha(s)\,\mu(ds)$.

\begin{definition}[Integrable cone]
An \emph{integrable cone} is an integrable pre-cone $C$ such that for all s-finite measures $\mu$ on $\Real$ and all $\alpha \in M_C$, if $$\sup_{m \in \test_C,r\in \Real} \int m(\alpha(s),r)\,\mu(ds) < +\infty,$$ then $\int \alpha(s)\,\mu(ds)$ is defined.
\end{definition}

\begin{definition}[Integrable morphisms]
Let $C,D$ be integrable cones. An \emph{integrable morphism} from $C$ to $D$ is a map $f : C \to D$ such that:\begin{itemize}
\item $f$ is a morphism of quasi-Borel spaces (i.e. for all $\alpha \in M_C$, $f \circ \alpha \in M_D$);
\item for all $x \in C$, $\norm{f(x)} \leq \norm{x}$;
\item for all s-finite measures $\mu$ on $\Real$ and all $\alpha \in M_C$, if $\int \alpha(s)\,\mu(ds)$ is defined, then $\int f(\alpha(s))\,\mu(ds)$ is defined and equal to $f(\int \alpha(s)\,\mu(ds))$.
\end{itemize}
\end{definition}

Integrable cones and integrable morphisms between them form a category which we will denote by $\ICONES$.

\begin{example} Here are some example taken from~\cite{EhrhardGeoffroy25}.\label{ex:Icone}
  \begin{itemize}
    \item The set $\Rpos$ forms an integrable cone,
    \item The space of finite measure over any measurable space is an integrable cone,
    \item There exists a full and faithful strong monoidal functor 
    $\ic:\PCOH\to\ICONES$
    such that for all PCS $X$, $\points(X) = \coneball{\ic(X)}$, 
    more on this in~\cref{cor:iso:ic}.
  \end{itemize}
\end{example}

\begin{definition}
Let $C$ be an integrable cone.
For all $x,y \in C$, we let $x+y = \int \alpha(r)\,\mu(dr)$, where $\mu$ is the counting measure on $\{0,1\}$ and $\alpha$ is any map in $M_C$ such that $\alpha(0) = x$ and $\alpha(1) = y$;

For all $x \in C$ and all $\lambda \in \Rpos$, we let $\lambda y = \int \alpha(r)\,\mu(dr)$, where $\mu$ is $\lambda$ times the the Dirac measure at $\{0\}$ and $\alpha$ is any map in $M_C$ such that $\alpha(0) = x$;

For all $(x_i)_{i\in\mathbb{N}}$, we let $\sum_{i \in \mathbb{N}} x_i = \int \alpha(r)\,\mu(dr)$, where $\mu$ is the counting measure on $\mathbb{N}$ and $\alpha$ is any map in $M_C$ such that $\alpha(i) = x_i$ for all $i$.
\end{definition}

One can check that $x+y$ and $\lambda x$ are always defined and that 
these two operations make $C$ an $\Rpos$-semimodule. In contrast, 
$\sum_{i \in \mathbb{N}} x_i$ is not always defined.

We define a binary relation $\leqslant_C$ on $C$ as follows: $x \leqslant_C y$ 
if and only if there exists $z \in C$ such that $x + z = y$. This relation 
is a partial order.

\begin{definition} \label{def:pcm:cone}
  Let $C$ be an integrable cone. The unit ball $\coneball C$ of $C$ 
  is endowed with the structure of an additive domain as follows: 
  A family $(x_i)_{i \in I} \in (\coneball C)^I$ is summable if 
  $\sum_{i \in I} x_i$ is defined and is in $\coneball C$, and then
   its sum is $\sum_{i \in I} x_i$.
\end{definition}

Given two integrable cones $A,B$, 
we define an integrable cone $A \linarrow B$ by:
\begin{itemize}
\item its underlying set is the set of all maps $f : A \to B$ such that there exists $\lambda > 0$ such that $\lambda f \in \ICONES(A,B)$;
\item $\test_{A \linarrow B}$ is the set of all maps of the form $((f,r) \mapsto m(f(\alpha(r)),r))$ where $m \in \test_B$, $\alpha \in M_A$, and the image of $\alpha$ is included in $\coneball A$.
\end{itemize}
In particular, $\ICONES(A,B) = \coneball{A \linarrow B}$, which gives $\ICONES$ the structure of a PCM-category.
In addition, for all integrable cones $A$, the functor 
$A \linarrow \cdot : \ICONES \to \ICONES$ has a left adjoint $\cdot \otimes A$ 
which makes $(\ICONES, \otimes, \Rpos, \linarrow)$ 
a symmetric monoidal closed category \cite[Thm.~5.15]{EhrhardGeoffroy25}. 
Moreover, the monoidal product is strongly distributive 
\cite[Thm.~5.12]{EhrhardGeoffroy25}. Finallay, $\ICONES$ is Cartesian 
as a PCM-category \cite[Thm.~4.16]{EhrhardGeoffroy25}. In other words:

\begin{proposition}\label{prop:icones:pcm}
  $\ICONES$ is a symmetric monoidal closed and cartesian
  PCM-category (see \cref{def:sum-closure}).
\end{proposition}

\subsection{Integrable cones and analytic functions}

\label{sec:acones}




\begin{definition}
 Let $A,B$ be integrable cones and $n \in \mathbb N$. Let
 $\SYM_{n}(A,B)$ be the integrable cone composed of all $f \in \tensPow{A}{n} \linarrow B$ such that $f \circ \permfunc \sigma = f$ for all permutations $\sigma$ of $\{1,\ldots,n\}$.
\end{definition} 
 
\begin{definition} \label{def:homogeneous-polynomial}
  Let $A,B$ be integrable cones and $n \in \mathbb N$. An $n$-homogeneous polynomial map from $A$ to $B$ is a map $f:A\to B$ such that there
  exists a (necessarily unique \cite[Lem.~8.6]{EhrhardGeoffroy25}) map $\homsn f\in\SYM_{n}(A,B)$ such that for all $x\in A,\ f(x)=L_nf(\tensPow{x}{n})$.
  The map $\homsn f$ is called the linearization of $f$. 

  We denote as $\HPOL_n(A,B)$ the integrable cone composed of $n$-homogeneous polynomial maps. Note that
    $\tfrac{n!}{n^n}\homsn\in\ICONES(\HPOL_n(A,B), \SYM_n(A,B))$ \cite[Thm.~8.9]{EhrhardGeoffroy25}.
\end{definition} 

\begin{definition}{\cite[Def.~8.10]{EhrhardGeoffroy25}}
Let $A,B$ be integrable cones. An \emph{analytic map} from $A$ to $B$ is a map $f : \coneball A \to B$ such that
\begin{itemize}
\item $\sup_{x \in \coneball A} \norm{f(x)} < +\infty$,
\item there exists a (nessarily unique \cite[Lem.~8.11]{EhrhardGeoffroy25}) family $$(\hompn(f) \in \HPOL_n(A,B))_{n \in \mathbb N}$$ such that $f(x) = \sum_{n \in \mathbb N} \hompn(f)(x)$ for all $x \in \coneball A$.
\end{itemize}
Analytic maps from $A$ to $B$ form an integrable cone, which we will denote by $A \Rightarrow B$.
Note that $\hompn\in\ICONES(A \Rightarrow B,\HPOL_n(A,B))$ \cite[Lem.~8.12]{EhrhardGeoffroy25}.
\end{definition}

Let $A,B$ be integrable cones. An \emph{analytic morphism} from $A$ to $B$ is an analytic map $f \in A \Rightarrow B$ such that $f(x) \in \coneball B$ for all $x \in \coneball A$. Integrable cones and analytic morphisms between them form a category which we will denote by $\ACONES$.

The inclusion functor from $\ICONES$ to $\ACONES$ has a right adjoint, which induces a comonad $\bang$ on $\ICONES$ which makes $\ICONES$ a linear category 
\cite[Sec.~9]{EhrhardGeoffroy25}. We denote by $\nl_B\in\ACONES(B, !B)$ the unit of this comonad and by $\der_B\in\ICONES(!B,B)$ its counit.

For any $x\in\coneball{B}$, we write $\prom{x}$ for $\nl_B(x)$. 
Two maps $f,g \in \ICONES(!A_1\otimes\ldots\otimes!A_n,C)$ are equal if and only if  $f(\prom{x_1}\otimes\ldots\otimes \prom{x_n}) = g(\prom{x_1}\otimes\ldots\otimes \prom{x_n})$ for 
all $(x_i\in\coneball{B_i})_{i\leq n}$ \cite[Lem.~9.2]{EhrhardGeoffroy25}. In particular, the map
$\der_A$ and the canonical comonoid structure on $!A$ \cite[Thm.~9.5]{EhrhardGeoffroy25}
are completely determined by the fact that
\begin{equation*}
  \forall x\in\coneball{A}\quad \der_A(\prom{x})=x \quad\text{and}\quad \contrn(\prom{x})=\tensPow{(\prom{x})}{n}.
\end{equation*}

The analytic morphism $\nl_A\in\ACONES(A,!A)$ can be seen as the identity $\id_{!A}\in\ICONES(!A,!A)$ through the 
adjunction. 
 We define $\homln$  as the $n$th homogeneous component of  $\nl$: 
 $ \homln_A=\homsn\circ\hompn\,(\nl_A)\in \SYM_n(A,!A)$, i.e.
\begin{equation*}
  \forall x\in\coneball{A}\ \nl_A(x)=\sum_{n=0}^\infty\homln(\tensPow{x}{n}).
\end{equation*}
Note that $\norm{\homln_A} \leq \tfrac{n^n}{n!}$, but it is not the case in general that $\homln_A\in \ICONES(\tensPow A n, \bang A)$ (which would mean $\norm{\homln_A} \leq 1$). This is similar to what happens in $\PCOH$ (\cref{ex:hnotamorphism}). Nevertheless, integrable cones enjoy a form of Taylor expansion:

\begin{proposition} \label{prop:icones-taylor} For all $n \in \N$, $\homln_A \circ \dern_A$ 
  is a morphism in $\ICONES(\bang A, \bang A)$ and
  $\id_{!A} = \sum_{n \in \N} \homln_A \circ \dern_A$
\end{proposition}
\begin{proof}
  For all $x \in \coneball A$, by definition of contraction and functoriality of dereliction,
  $\dern_A (\prom x ) = \tensPow \der n_A \compl \contrn_A (\prom x) 
                    = \tensPow \der n_A (\tensPow{(\prom x)}{n})
                    = \tensPow {(\der_A (\prom x))} n 
                    = \tensPow x n$.
  Therefore 
  $\sum_{n \in \N} (\homln_A \circ \dern_A)(\prom x) 
  = \sum_{n \in \N} \homln_A(\tensPow x n )
  = \prom x$.
In other words, $\sum_{n \in \N} \homln_A \circ \dern_A \circ \nl_A \in \ACONES(A, \bang A)$ and $\sum_{n \in \N} \homln_A \circ \dern_A \circ \nl_A = \nl_A$. This implies that $\sum_{n \in \N} \homln_A \circ \dern_A \circ \nl_A \circ \der_A \in \ICONES(\bang A, \bang A)$ and $\sum_{n \in \N} \homln_A \circ \dern_A \circ \nl_A \circ \der_A = \nl_A \circ \der_A$, i.e. $\sum_{n \in \N} \homln_A \circ \dern_A \in \ICONES(\bang A, \bang A)$ and $\sum_{n \in \N} \homln_A \circ \dern_A = \id_{!A}$.
\end{proof}

\begin{corollary}
  $\ICONES$ is finitary.
\end{corollary}
\begin{proof}
  For all $f \in A \linarrow \bang B$, $f= \sum_{n\in\N}\homln\circ\dern\circ f$ (\cref{prop:icones-taylor}).
  We deduce that $\dern$ are jointly monic and conclude by \cref{prop:dern-jmonic}.
\end{proof}

\begin{theorem} \label{thm:lafont:proba}
  $\ICONES$ is Lafont.
\end{theorem}
\begin{proof}
We reason by guess and check. For the guess part,
let us assume that $\comonProm{\id_C}$ 
described by~\cref{thm:finitary-lafont} exists.
Then by \cref{prop:icones-taylor}, we should have
\[ \comonProm{\id_C} \sumsub \sum_{n \in \N} (\homln \compl \dern \compl \comonProm{\id_C})
= \sum_{n \in \N} (\homln \compl \comoncmn). \]
Conversely, if $\sum_{n \in \N} \homln \compl \comoncmn$ is defined then it is 
straightforward to check that 
$\dern \compl \sum_{n \in \N} \homln \compl \comoncmn = \dern$.
So $\ICONES$ is Lafont if and only if the sum $\sum_{n\in\N}\homln_C\circ\comoncmn$ is
well-defined and is in $\ICONES(C,\bang C)$.

Let us prove that it is the case.
By~\Cref{prop:icones:pcm}, $\ICONES(C, \bang C)$, is an additive domain.
Thus, it suffices to prove that $\sum_{n = 0}^N \homln_C \circ \comoncmn$
belongs to $\ICONES(C,\bang C)$ for all $N \in \N$ to conclude.
Remember that $\homln_C$ is not a morphism from $\tensPow C n$ to $\bang C$, 
as it only behaves correctly on homogeneous inputs $\tensPow x n$, that is $\sum_{n\in \N}\homln_C(\tensPow x n)=\prom x$.
The key of the proof is to consider for all $p > n$ the morphism 
$\comonErase n p: \tensPow C p \arrow \tensPow C n$ built as the barycentric combination 
\[ \comonErase n p = \frac{1}{\setCard{\INJ(n, p)}} 
  \sum_{\tau \in \INJ(n, p)} \comonInj{\tau} \]
where the morphism $\comonInj{\tau} : \tensPow C p \arrow \tensPow C n$ is defined in~\cref{eq:comonoid-injection}.
Then by~\cref{lemma:comon-inj} $\comonErase n p \compl \comoncmn[p] = \comoncmn$. This
implies that for all $p\ge N$, 
\begin{equation}\label{eq:lafont:proba} 
  \sum_{n = 0}^N \homln_C \compl \comoncmn 
= \big(\sum_{n = 0}^N \homln_C \compl \comonErase n p \big) \compl \comoncmn[p]. 
\end{equation}

Now, we can prove (see \cref{lemma:erase-homogenous}) 
that for all $(x_i)_{i \in \N} \in (\coneball C)^{\N}$,
the vector $\comonErase n p \cdot (x_1 \tens \cdots \tens x_p)$
becomes arbitrarily close to the homogenous vector 
$\tensPow{\big(\frac{1}{p} \sum_{i=1}^p x_i \big)}{n}$ as $p$ increases.
We refer to \cref{app:icones-lafont} for a proof of this lemma.

\begin{lemma} \label{lemma:erase-homogenous}
  $\forall (x_i)_{i=1}^p \in \coneball{C}^p$,
  $\comonErase n p \cdot (x_1 \tens \cdots \tens x_p) 
\leq \frac{p^N (p-N)!}{p!} 
        \tensPow{\big( \frac{1}{p} \sum_{i=1}^p x_i \big)}{n}$.
\end{lemma}

Since $\homln$ is well-behaved on homogeneous inputs, we can
prove (see \cref{lemma:almost-morphism}) that
$\sum_{n=0}^N \homln_C \circ \comonErase p n$ becomes 
close to a morphism from $C$ to $\bang C$ as $p$ increases.

\begin{lemma} \label{lemma:almost-morphism}
$\forall p \in \N, \forall N < p$,  
$\frac{p!}{p^N (p - N)!} \cdot
\sum_{n=0}^N (\homln_C \compl \comonErase p n) \in \ICONES(\tensPow C p, \bang C)$.
\end{lemma}

We refer to \cref{app:icones-lafont} for a proof.
Now, by \cref{lemma:almost-morphism} above and 
\cref{eq:lafont:proba}, we conclude that for all $p \in \N$,
$\norm{ \sum_{n=0}^N \homln_C \compl \comoncmn  } \leq \frac{p^N (p - N)!}{p!}$;
but $\lim_{p \arrow +\infty} \frac{p^N (p-N)!}{p!} = 1$,
so $\sum_{n=0}^N \homln \cdot \comoncmn \in \ICONES(C, \bang C)$.
\end{proof}

\begin{remark}
  By design, the morphism $\comonErase n p$ equalizes all symmetries: $\comonInj \sigma \compl 
  \comonErase n p = \comonErase n p$. 
  As such, the morphisms $\comonErase n p$ can be seen as a unquotiented version of the draw 
  and delete chain tied to de Finetti's theorem, see \cite[Sec.~2.3]{Crubille26}.
\end{remark}

Our result allows us to prove that the exponential of probabilistic coherent spaces coincides
with the analytic exponential of cones as conjectured by~\cite{EhrhardGeoffroy25}.
The proof is given in \cref{app:icones-lafont-application}.
\begin{corollary}\label{cor:iso:ic}
  For all probabilistic coherent spaces $X$, the integrable cone induced 
  by $\ic(!X)$ 
  (see~\cref{ex:Icone}) is isomorphic to $!\mathrm{ic}(X)$.
\end{corollary}

\begin{remark}\label{rk:pcoh}
 As we already explained in \cref{sec:pcoh}, the proof of \cref{thm:lafont:proba}
 adapts directly to $\PCOH$. The counterpart of \cref{prop:icones-taylor} is given 
 by \cref{prop:web-taylor}.
Alternatively, \cref{cor:iso:ic} implies that $\PCOH$ is Lafont since $\ACONES$ is Lafont and any analytic morphisms
between probabilistic coherent spaces is a $\PCOH$ morphism.
\end{remark}


\bibliography{biblio}

\appendix

\newpage 
\section{LL structure of web models}

\label{app:web-models}

We describe in this section the LL structure of a web model 
$\WEBPOS$.

\paragraph{Symmetric monoidal closed structure.}
This structure is detailed in the main body of this paper.
The category $\WEBPOS$ is $*$-autonomous, with 
dualizing object $\bot = \orth{\smone}$.

\paragraph{Products and coproducts.}
It has products and coproducts with webs
$\web{\withFam X_i} = \web{\plusFam X_i} = 
\bigcup_{i \in I} \set{i} \times X_i$.
We can define for all $i \in I$ injections 
$\inj_i \in \vrigpos{X_i \linarrow \left(\plusFam X_i\right)}$ 
and projections $\proj_{i} \in \vrigpos{\left(\withFam X_i \right) \linarrow X_i}$
by $(\inj_i)_{a, (j, a')} = (\proj_i)_{(j, a), a'} = \kronecker i j \kronecker a {a'}$,
and we set
\[ \points{\Big(\withFam X_i \Big)} = \orth{\set{\inj_i \cdot x_i \st 
x_i \in \points \orth{X_i} }} \qquad 
\points{\Big(\plusFam X_i \Big)} = \biorth{\set{\inj_i \cdot x_i \st 
x_i \in \points X_i }}. \]
In particular the initial and terminal object is 
$\top = (\emptyset, \set{0})$.

\paragraph{Exponential.}
The exponential of 
an $\rigpos$-space $X$ is given by: 
\begin{align*}
\web{\bang X} &= \set{m \in \Mfin{\web X} \st \exists x \in \points X 
\text{ such that } \forall a \in m, x_a \text{ is invertible}}\\
\points{(\bang X)} &= \biorth{\set{\prom x \st x \in \points X}} 
\text{ where } (\prom x)_{[a_1, \ldots, a_n]} =
x^{[a_1, \ldots, a_n]} = x_{a_1} \cdots x_{a_n} 
\end{align*}
More often than not, $\web{\bang X} = \Mfin{\web X}$ but this 
is not true in general. For example,
the web of $\bang X$ in coherence spaces 
only consists of multisets whose support is a clique.
This distinction ensures that
$\points{(\bang X)}$ is always covering.

\paragraph{Structural maps.} All the structural maps are summarized in \cref{fig:web-ll}.
These maps are morphisms by the predual characterization of 
\cref{thm:predual-characterization}.

\section{Proof on finitary categories (\cref{sec:finitary-category})}

\subsection{Proof of \cref{prop:dern-jmonic}}

\label{app:easy-finitary}

Let us write $\proj_i: X_1\with X_2\to X_i$ 
the projections of the cartesian product, 
and define $\iota_1 = \prodPair{\id_{X_1}}{0} 
: X_1 \to X_1\with X_2$ and $\iota_2 = 
\prodPair{0}{\id_{X_2}} : X_2 \to X_1 \with X_2$.
It immediately follows by compatibility between the PCM structure 
and the products that 
$\iota_1 \compl \proj_1 + \iota_2 \compl \proj_2 $ is defined and that
\begin{equation} \label{eq:product-sum}
  \iota_1 \compl \proj_1 + \iota_2 \compl \proj_2 
= \id_{X_1 \with X_2}.
\end{equation}

\begin{lemma}\label{lemma:proj-jmonic}
  Let $\catLL$ be a monoidal and cartesian PCM enriched
  category.
  For any $k\in\N$, the morphisms 
  $(p_{i_1} \tens \cdots \tens p_{i_k})_{(i_1,\cdots,i_k)}$ are 
  jointly monic.
\end{lemma}

\begin{proof}
  Let $f, g : X \arrow (X_1 \with X_2) \tens \cdots \tens (X_1 \with X_2)$ 
  be two morphisms such that 
  $(p_{i_1} \tens \cdots \tens p_{i_k}) \compl f = 
  (p_{i_1} \tens \cdots \tens p_{i_k}) \compl g$ for all 
  $i_1, \ldots, i_k \in \set{0, 1}$. Then,
  \begin{align*} 
    f &= \tensPow{(\id_{X_1 \with X_2})}{k} \compl f \\ 
    &= \tensPow{(\iota_1 \compl \proj_1 + \iota_2 \compl \proj_2 )}{k} \compl f 
      \tag*{by \cref{eq:product-sum}} \\
    &\sumsub \sum_{i_1, \ldots, i_k \in \set{0,1}} 
      \big((\iota_{i_1} \compl \proj_{i_1}) \tens 
      \cdots \tens (\iota_{i_k} \compl \proj_{i_k})\big) 
      \compl f \tag*{by PCM-enrichement}\\
    &= \sum_{i_1, \ldots, i_k \in \set{0,1}} 
      \big((\iota_{i_1} \compl \proj_{i_1}) \tens 
      \cdots \tens (\iota_{i_k} \compl \proj_{i_k})\big) 
      \compl g \tag*{by assumption} \\ 
    &\sumsubinv g \tag*{by the same computation}
  \end{align*} 
  Thus $f = g$.
\end{proof}

\begin{proof}[Proof of \cref{prop:dern-jmonic}]
  We do the proof for $k=2$, for the sake of conciseness. The general case is similar.
  Let $(i_j)_j\in \{1,2\}^n$. Let $n_1$ be the number of $i_j$
  that are equal to $1$, and $n_2$ the number of $i_j$ 
  equal to $2$.
  Let $\tau$ be a permutation such that $i_{\tau_j}=1$ 
  when $j\leq n_1$ and such that $i_{\tau_j}=2$ 
  when $j> n_1$. Then it follows by standard properties of 
  Seely Category that
  \begin{align*}
    \dern[i_1]\otimes\dern[i_2]
    &=
    (\tensPow{p_1}{i_1}\otimes \tensPow{p_2}{i_2})
    \circ 
    \dern \circ \seelyTwo\\
    &=
    (\tensPow{p_1}{i_1}\otimes \tensPow{p_2}{i_2})
    \circ \Bij{\tau}\circ
    \dern \circ \seelyTwo\tag*{by symmetry of contraction}
    \\
    &=
    \Bij{\tau}
    \circ
    (p_{i_1}\otimes\cdots\otimes p_{i_n})
    \circ
    \dern \circ \seelyTwo\tag*{by naturality of $\tau$.}
  \end{align*}

  Let us prove now the joint monotonicity of $(\dern[i_1] \tens \dern[i_2])_{i_1, i_2 \in \N}$.
  Assume that $(\dern[i_1]\otimes\dern[i_2])\circ f = (\dern[i_1]\otimes\dern[i_2])\circ g$.
  Then 
  \[ \Bij{\tau}
    \circ
    (p_{i_1}\otimes\cdots\otimes p_{i_n})
    \circ
    \dern \circ \seelyTwo\circ f=\Bij{\tau}
    \circ
    (p_{i_1}\otimes\cdots\otimes p_{i_n})
    \circ
    \dern \circ \seelyTwo\circ g \] 
    and since $\Bij{\tau}$ is an iso, 
    $(p_{i_1}\otimes\cdots\otimes p_{i_n})
    \circ
    \dern \circ \seelyTwo\circ f=
    (p_{i_1}\otimes\cdots\otimes p_{i_n})
    \circ
    \dern \circ \seelyTwo\circ g$.
    It follows by~\Cref{lemma:proj-jmonic} on joint monicity of projections that
    $\dern\circ\seelyTwo\circ f=\dern\circ\seelyTwo\circ g$.
    By joint monicity of the collection of $\dern$, we deduce that 
    $\seelyTwo\circ f=\seelyTwo\circ g$, and thus
    we conclude that $f=g$ since $\seelyTwo$ is an isomorphism.
\end{proof}

\subsection{Proof of \cref{lemma:comonoid-morphism-char}}

\label{app:comonoid-morphism-char}

\begin{proof}[Proof of \cref{lemma:comonoid-morphism-char}]
Assume that 
$\comonProm{f}$ is a comonoid morphism and $\der_X \compl \comonProm f 
  = f$. Then $\dern_X \compl \comonProm f 
  = \tensPow{f}{n} \compl \comoncmn$ by the following diagram chase 
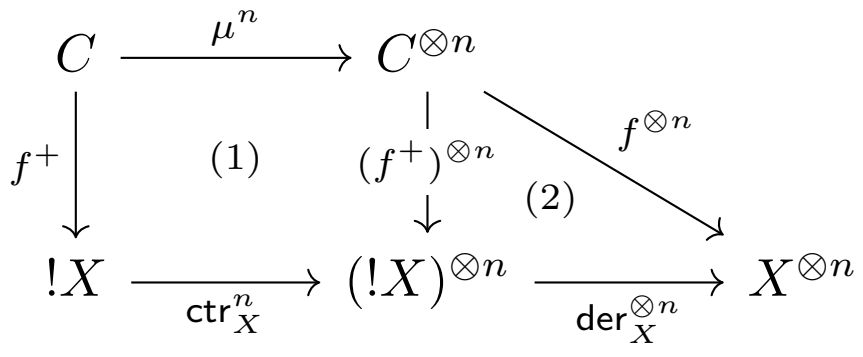
\[ 
\begin{tikzcd}[row sep = large, column sep = large]
	C & {\tensPow C n} & \\
	{\bang X} & {\tensPow{(\bang X)} n} & {\tensPow X n}
	\arrow["\comoncmn", from=1-1, to=1-2]
	\arrow["{\comonProm f}"', from=1-1, to=2-1]
	\arrow["{(1)}"{description}, draw=none, from=1-1, to=2-2]
	\arrow["{\tensPow{(\comonProm f)}{n}}"{description}, from=1-2, to=2-2]
	\arrow[""{name=0, anchor=center, inner sep=0}, "{\tensPow f n}", from=1-2, to=2-3]
	\arrow["{\contrn_X}"', from=2-1, to=2-2]
	\arrow["{\tensPow {\der_X} n}"', from=2-2, to=2-3]
	\arrow["{(2)}"{description}, draw=none, from=2-2, to=0]
\end{tikzcd} \]
where $(1)$ holds because $\comonProm f$ is a comonoid morphism, and $(2)$
holds by assumption.
Conversely, assume that $\dern_X \compl \comonProm f 
  = \tensPow{f}{n} \compl \comoncmn$.
  In particular, \begin{itemize}
    \item $\der_X \compl \comonProm f = f$ by assumption on $n=1$
    \item $\dern[0]_X = \weak_X$ by definition and thus 
  $\weak_X \compl \comonProm f = \weak_X$ by assumption on $n=0$. 
  \end{itemize}
  Thus, we only need to prove that 
  $\contr_X \compl \comonProm f = (\comonProm f \tens \comonProm f) \compl 
  \comoncmn[2]$ to conclude the proof. This is a consequence 
  of the joint monicity of the 
  $\dern[i_1] \tens \dern[i_2]$ and of the following diagram chase.
  
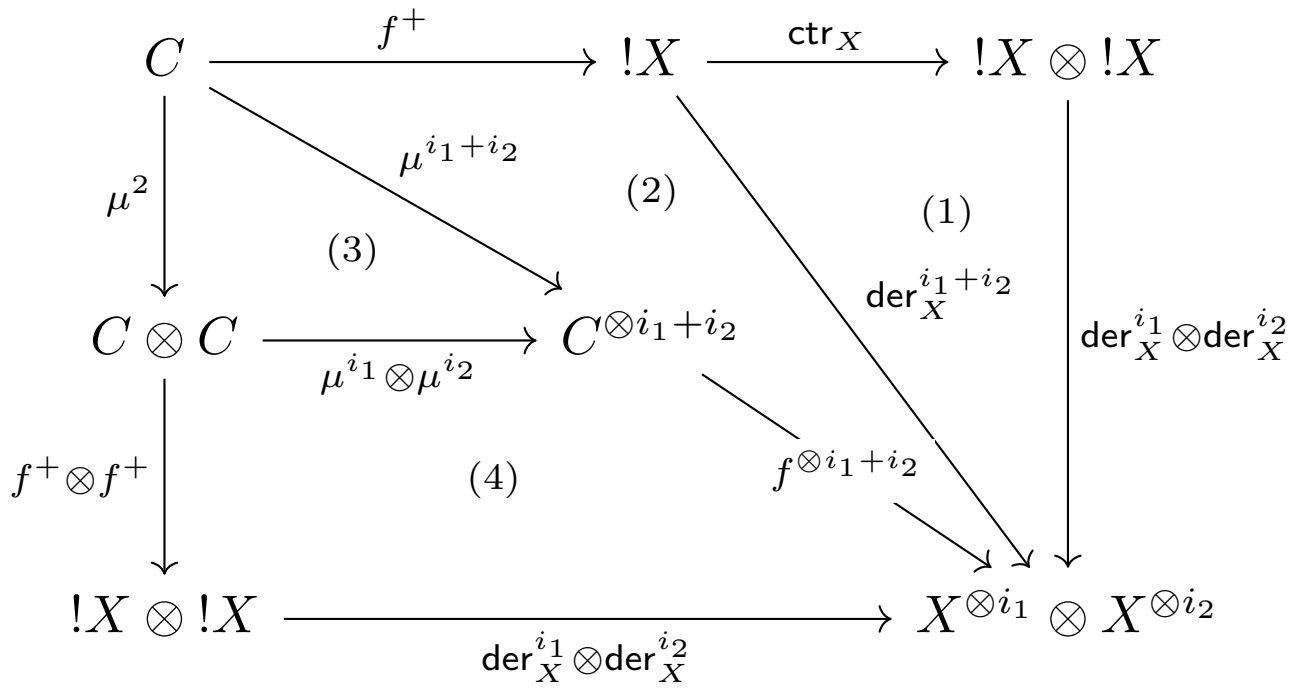
\[ 
\begin{tikzcd}
	C && {\bang X} & {\bang X \tens \bang X} \\
	\\
	{C \tens C} && {\tensPow C {i_1 + i_2}} \\
	\\
	{\bang X \tens \bang X} &&& {\tensPow X {i_1} \tens \tensPow X {i_2}}
	\arrow["{\comonProm f}", from=1-1, to=1-3]
	\arrow[""{name=0, anchor=center, inner sep=0}, "{\comoncmn[2]}"', from=1-1, to=3-1]
	\arrow["{\comoncmn[i_1 + i_2]}", from=1-1, to=3-3]
	\arrow["{\contr_X}", from=1-3, to=1-4]
	\arrow["{(2)}"{description}, draw=none, from=1-3, to=3-3]
	\arrow[""{name=1, anchor=center, inner sep=0}, "{\dern[i_1 + i_2]_X}", from=1-3, to=5-4]
	\arrow["{\dern[i_1]_X \tens \dern[i_2]_X}", from=1-4, to=5-4]
	\arrow[""{name=2, anchor=center, inner sep=0}, "{\comoncmn[i_1] \tens \comoncmn[i_2]}"', from=3-1, to=3-3]
	\arrow["{\comonProm f \tens \comonProm f}"', from=3-1, to=5-1]
	\arrow["{\tensPow f {i_1 + i_2}}"{description}, from=3-3, to=5-4]
	\arrow[""{name=3, anchor=center, inner sep=0}, "{\dern[i_1]_X \tens \dern[i_2]_X}"', from=5-1, to=5-4]
	\arrow["{(3)}"{description}, draw=none, from=0, to=3-3]
	\arrow["{(1)}"{description}, draw=none, from=1-4, to=1]
	\arrow["{(4)}"{description}, draw=none, from=2, to=3]
\end{tikzcd}\]
where $(1)$ is easily checked by definition of $\dern[i_1 + i_2]_X$ and standard 
properties of commutative comonoids (on $\contrn[i_1 + i_2]_X$),
$(2)$ holds by assumption, 
$(3)$ is by standard properties of commutative comonoids (on $\comoncmn[i_1 + i_2]$), 
and $(4)$ holds by assumption.
\end{proof}

\subsection{Proof of \cref{thm:finitary-lafont}}

\label{app:finitary-lafont}

\begin{proof}[Proof that $(3) \Rightarrow (2)$]
For all comonoid 
$(C, (\comoncmn)_{n \in \N})$ and $f : C \arrow X$, let us define 
$\comonProm f = \bang f \compl \comonProm{\id_C}$.
We can then easily check by the following diagram chase that 
$\dern_X \compl \comonProm f = \tensPow f {n} \compl \comoncmn$.
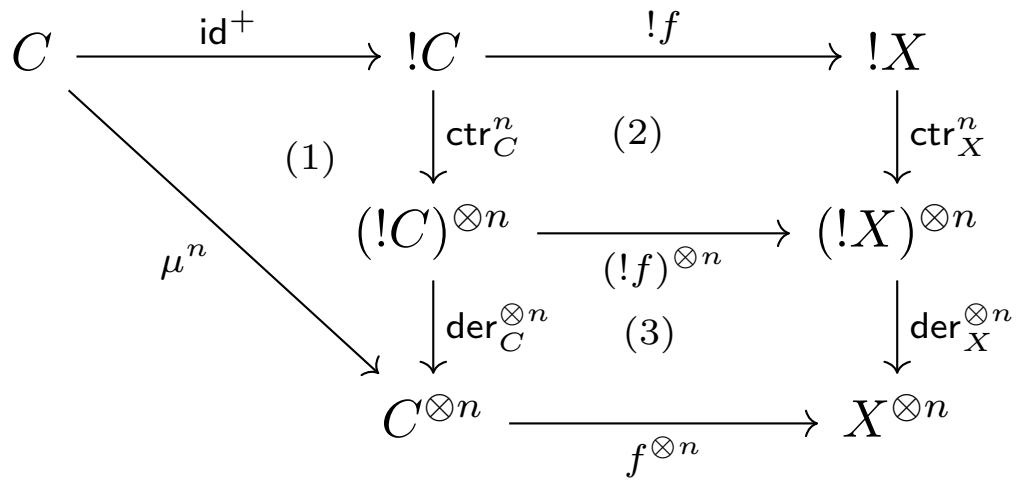
\[
\begin{tikzcd}[column sep = huge]
	C & {\bang C} & {\bang X} \\
	& {\tensPow {(\bang C)} n} & {\tensPow{(\bang X)} n} \\
	& {\tensPow C n} & {\tensPow X n}
	\arrow["{\comonProm {\id}}", from=1-1, to=1-2]
	\arrow[""{name=0, anchor=center, inner sep=0}, "\comoncmn"', from=1-1, to=3-2]
	\arrow["{\bang f}", from=1-2, to=1-3]
	\arrow["{\contrn_C}", from=1-2, to=2-2]
	\arrow["{(2)}"{description}, draw=none, from=1-2, to=2-3]
	\arrow["{\contrn_X}", from=1-3, to=2-3]
	\arrow["{\tensPow{(\bang f)} n}"', from=2-2, to=2-3]
	\arrow["{\tensPow {\der_C} n}", from=2-2, to=3-2]
	\arrow["{\tensPow {\der_X} n}", from=2-3, to=3-3]
	\arrow["{(3)}"{description}, draw=none, from=3-2, to=2-3]
	\arrow["{\tensPow f n}"', from=3-2, to=3-3]
	\arrow["{(1)}"{description}, draw=none, from=1-2, to=0]
\end{tikzcd} \]
where $(1)$ holds by assumption, definition of $\dern_C$ and \Cref{lemma:comonoid-morphism-char}, $(2)$ holds by naturality
of $\contrn$, and $(3)$ holds by naturality
of $\der$. This concludes the proof.
\end{proof}

\section{Example and non example of Lafonts models}

\subsection{Proof that Finiteness spaces are Lafont}
\label{app:fin:lafont}

Both \cref{lemma:piC_union,lemma:uniform-bound} are lemmas 
on the relation finiteness spaces of \cref{ex:web-models-positive},
in which the coefficients of the PCR are simply boolean.

\begin{proof}[Proof of \cref{lemma:piC_union}]
  The morphism $\homln:\tensPow{C}{n}\to \bang C$ is defined in \cref{eq:homln}.
  Since the coefficients in relational finiteness spaces are 
  all boolean, we simply have 
  $\homln_{(a_1, \ldots, a_n), m} = \kronecker{m}{[a_1, \ldots, a_n]}$.
  It follows that 
    \begin{equation*}
    \forall z\in \points(\tensPow{C}{n}),\ \forall m\in \web{\bang C},\ 
    (\homln\cdot z)_m=\smashSpace{\sum_{(a_1,\dots,a_n)\in\enum{m}}}z_{a_1,\dots,a_n}
    \end{equation*}
    Thus, $\pi_{C}(\homln\cdot z)=\bigcup_{i = 1}^n \pi_i(z)$ and, 
    choosing $z=\comoncmn\cdot \supp{x}$, we get
    \begin{equation*}
      \pi_{C}(\homln\circ \comoncmn\cdot \supp{x})=\bigcup_i \pi_i(\comoncmn\cdot \supp{x}).
    \end{equation*}
\end{proof}

\begin{proof}[Proof of \cref{lemma:uniform-bound}]
 Let $\permfunc{(1i)}:\tensPow{C}{n}\to\tensPow{C}{n}$ be the 
 swap of first and $i$th components of $\tensPow{C}{n}$ given 
 in \cref{prop:permutation}.  
 Then, $\comonInj{(1i)}\circ \comoncmn = \comoncmn$ by commutativity
 of $C$.
    Thus, 
    \begin{equation*}
    \pi_i(\comoncmn[n]\cdot \supp{x})=\pi_1(\comonInj{(1i)}\circ\comoncmn\cdot \supp{x})
      =\pi_1(\comoncmn\cdot \supp{x}).
    \end{equation*}
    Besides, by associativity of $C$, we have 
    $\comoncmn = (id\otimes\comoncmn[n-1])\circ \comoncmn[2]$. Thus,
    \begin{equation*}
      \pi_i(\supp{\comoncmn\cdot x})
      = \pi_1(\supp{\comoncmn\cdot x})
      = \pi_1(\supp{\comoncmn[2]\cdot x})
    \end{equation*}
\end{proof}

\subsection{Proof that Köthe spaces are not Lafont}

\label{app:kothe-not-lafont}

\begin{proof}[Proof of \cref{lem:kothe-comonoid}]
  We can easliy check that for all $x \in \points(\kComon)$,
  $\kComoncu \cdot x$ is defined and is given by
  \[ (\kComoncu \cdot x)_* = x_0, \] which belongs 
  to $\points(1) = \Rpos$. Thus, $\kComoncu \in \points(C \linarrow 1)$ 
  by \cite{TassonWalch26}.
  We can also similarly check that 
  for all $x \in \points(\kComon)$, 
  $\kComoncm \cdot x$ is defined and is given by 
  $(\kComoncm \cdot x)_{(i, j)} = x_{i + j}$. 
  Now, define the sequence $y \in \points(C)$ by 
  $y_n = \sup \set{x_k \st 0 \leq k \leq 2 n} + 1$ (hence $y_n\geq 1$).
  so that 
  \[(\kComoncm \cdot x)_{(i, j)} = 
  x_{i + j} \leq y_{\max(i, j)} \leq y_{\min(i, j)} y_{\max(i, j)} = 
  y_i y_j = (y \tens y)_{(i, j)} \in \points(C \tens C). \] 
 
  We conclude that $(\kComoncm \cdot x) \in \points(C \tens C)$
  by downward closure. Thus, $\kComoncm \in \points(C \linarrow C \tens C)$ 
  by \cite{TassonWalch26}.
  We can then easily check that $\kComoncu$ and $\kComoncm$ satisfy 
  the commutations required for commutative comonoids using that $(\N,+,0)$
  is a commutative monoid. 
\end{proof}

\begin{proof}[Proof of \cref{lemma:xprom-is-bad}]
  Define $y \in \Rpos^{\web{\bang X}}$ by 
  \[ y_{m} = \begin{cases}
    \frac{1}{\size{m} !} \text{ if } m = [1, \ldots, 1] \\ 
    0 \text{ otherwise}
  \end{cases} \] 
  Then, for all $x \in \points(\kComon)$, 
  $\scalar{\prom x}{y} = \sum_{n \in \N} \frac{x_1^n}{n!} = \exp(x_1)$
  converges, and thus $y \in \orth{\points(\bang \kComon)}$.
  However, if we define $x \in \points(\kComon)=\Rpos^\N$ by $x_i = i!$, 
  then 
  \[ \scalar{\comonProm{x}}{y} = \sum_{n \in \N} \frac{x_n}{n!} 
  = \sum_{n \in \N} 1 \] 
  does not converges. Thus, $\comonProm{x} \notin \biorth{\points(\bang \kComon)}
  = \points(\bang \kComon)$.
\end{proof}

\subsection{Proof that integrable cones are Lafont.}

\label{app:icones-lafont}


\begin{proof}[Proof of~\cref{lemma:erase-homogenous}]
  By the following computation,
  \begin{align*} 
    \comonErase n p \cdot (x_1 \tens \cdots \tens x_p) 
      &= \frac{1}{\setCard{\INJ(n, p)}} \sum_{\tau \in \INJ(n, p)} 
        \comonInj{\tau} \cdot (x_1 \tens \cdots \tens x_p) \\
      &= \frac{1}{\setCard{\INJ(n, p)}} \sum_{\tau \in \INJ(n, p)} 
        (x_{\tau(1)} \tens \cdots \tens x_{\tau(n)}) \prod_{i \notin \image{\tau}} (\comoncmn[0] \cdot x_i)
        \\
      &\leq \frac{1}{\setCard{\INJ(n, p)}} \sum_{\tau \in \INJ(n, p)} 
        (x_{\tau(1)} \tens \cdots \tens x_{\tau(n)}) \tag*{as $\comoncmn[0]\cdot x_i\in \pointsPcoh 1=[0,1]$} \\ 
      &\leq  \frac{1}{\setCard{\INJ(n, p)}} \sum_{\tau : \interval{1}{n} \arrow \interval{1}{p}} 
         (x_{\tau(1)} \tens \cdots \tens x_{\tau(n)}) \\ 
      &=  \frac{1}{\setCard{\INJ(n, p)}} 
        \tensPow{\big(\sum_{i=1}^p x_i \big)}{n} \\
      &= \frac{p^n}{\setCard{\INJ(n, p)}} 
        \tensPow{\big( \frac{1}{p} \sum_{i=1}^p x_i \big)}{n} \\
      &= \frac{p^n (p-n)!}{p!} 
        \tensPow{\big( \frac{1}{p} \sum_{i=1}^p x_i \big)}{n} \\ 
      &\leq \frac{p^N (p-N)!}{p!} 
        \tensPow{\big( \frac{1}{p} \sum_{i=1}^p x_i \big)}{n}
  \end{align*}
\end{proof}


\begin{proof}[Proof of~\cref{lemma:almost-morphism}]
  Let $x_1, \ldots, x_p \in \points C$. Then by \Cref{lemma:erase-homogenous},
  \[ \frac{p!}{p^N (p - N)!} \cdot
\sum_{n=0}^N (\homln_C \cdot \comonErase n p )  \cdot (x_1 \tens \cdots \tens x_p) 
  \leq \sum_{n=0}^n \Big( \homln_C \cdot \tensPow{\big( \frac{1}{p} \sum_{i=1}^p x_i \big)}{n} \Big) \] 
  On the other hand, observe that for all vector $x \in \pointsPcoh C$ we have
\[ \sum_{n=0}^N \homln_C \cdot \tensPow x n = 
    \left(\sum_{n=0}^N \homln_C \compl \dern\right) \cdot \prom{x}
    \leq \left(\sum_{n\in\N} \homln_C \compl \dern\right) \cdot \prom{x}
    = \prom{x}\]
Thus, taking $x = \frac{1}{p} \sum_{i=1}^p x_i$ we conclude that
  \[ \frac{p!}{p^N (p - N)!} \cdot
\sum_{n=0}^N (\homln_C \cdot \comonErase n p)  
        \cdot (x_1 \tens \cdots \tens x_p) 
  \leq \prom{\left( \frac{1}{p} \sum_{i=1}^p x_i \right)} \] 
  We conclude the proof by downward closure of cones.
\end{proof}

\subsection{Proof of \cref{cor:iso:ic}}

\label{app:icones-lafont-application}

Before proving \cref{cor:iso:ic}, let us give an overview of the 
definition of $\ic$, we refer 
  to~\cite[Sec.~10]{EhrhardGeoffroy25} for the full details.
  This functor maps a probabilistic coherent space $X = (\web{X}, \points(X))$ 
  to the cone 
  \[ \ic(X) = \set{\lambda x \st x \in \points(X) \text{ and } \lambda \in \Rpos} \]
  so that $\points(X) = \coneball{\ic(X)}$, with 
  $\norm{x} = \inf \set{\lambda > 0 \st \frac{1}{\lambda} x \in \points(X)}$.
  It is checked in~\cite{EhrhardGeoffroy25} that this is an integrable cone.
  Now, by \cref{thm:predual-characterization} there is a bijection 
  \begin{align*} 
    \matfun : \PCOH(X, Y) 
    &\arrow \set{f : \coneball{\ic(X)} \arrow \coneball{\ic(Y)} \text{ linear }} \\
    &= \set{f : \ic(X) \arrow \ic(Y) \text{ linear } \st \norm f \leq 1}
  \end{align*}
  given by $\matfun(t) : x \mapsto t \cdot x$ and 
  $\matfun^{-1}(f) = (f(e_a)_b)_{a \in \web X, b \in \web Y}$.
  But a bounded linear map $\coneball{\ic(X)} \arrow \coneball{\ic(Y)}$ is always 
  integrable by monotone convergence theorem, using that $\ic(X)$ and $\ic(Y)$ 
  are of countable dimension. Thus, 
  the bijection above induces a bijection 
  \[ \PCOH(X, Y) \simeq \ICONES(\ic(X), \ic(Y)) \]
  which gives us the full and faithful functorial action of $\ic$.
  Furthermore, this bijection is a natural isomorphism 
  in $\ICONES \big( \ic(X \linarrow Y), \ic(X) \linarrow \ic(Y) \big)$
  as explained in \cite[Thm.~10.7]{EhrhardGeoffroy25}.
  This isomorphism can be used to prove (see \cite[Thm.~10.8]{EhrhardGeoffroy25}) 
  that there exists a natural isomorphism
  \begin{equation} \label{eq:ic-strong-monoidal}
    \phi_{X, Y} \in \ICONES(\ic(X) \tens \ic(Y), \ic(X \tens Y)) 
  \end{equation}
  characterized by the following equations
  \[ \begin{cases} 
    \forall x \in \points(X) = \coneball{\ic(X)} \\
    \forall y \in \points(Y) = \coneball{\ic(Y)} \\ 
  \end{cases} ,
  \phi_{X, Y}(x \tens_{\ICONES} y) = x \tens_{\PCOH} y. \]
  It immediately follows from this characterization that $\phi$
  endows $\ic$ with the structure of a strong monoidal functor. 
  For the sake of conciseness, we will keep implicit every use of 
  $\phi$ in what follows.

\begin{proof}[Proof of~\cref{cor:iso:ic}]
  We now move on to our proof. For the sake of clarity, 
  we write $(\bang, \der, \dig)$ the exponential of $\PCOH$, and 
  $(\bang_a, \der_a, \dig_a)$ the exponential of integrable cones and analytic morphisms.
  Observe that for all $x \in \coneball{\ic(X)} = \points(X)$,
  \[\sum_{n \in \N} \ic(\homln)(\dern_a(x^{!_a}))
  = \sum_{n \in \N} \homln \cdot (\tensPow x n) = x^! \] 
  so similarly to the proof of \cref{prop:icones-taylor},
  $\varphi = \sum_{n \in \N} \ic(\homln) \compl \dern_a$ is defined
  in $\ICONES(!_a \ic(X), \ic(\bang X))$, 
  and satisfies $\varphi(x^{!_a}) = x^!$. 
  This morphism corresponds to the one described in 
  \cite[Rem.~10.9]{EhrhardGeoffroy25}.

  Let us find an inverse to this morphism.
  Since $\ic$ is strong monoidal, it preserves comonoids and 
  thus $(\mathrm{ic}(!X), \ic(\contrn)_{n \in \N})$ is a comonoid.
  By \cref{thm:lafont:proba},
  $\ICONES$ is Lafont, so by Item (2) of \cref{thm:finitary-lafont} applied on 
  $\ic(\der) \in \ICONES(\ic(!X), \ic(X))$,
  there exists a unique morphism 
  $\varepsilon \in \ICONES(\ic(\bang X), \bang_a(\ic(X)))$
  such that 
  \[ \dern_a \compl \varepsilon = \tensPow{\ic(\der)}{n} \compl \ic(\contrn)
  = \ic(\dern) \]
  It follows from this equation that for all $x \in \points(X) = \coneball{\ic(X)}$,
  \[ (\dern_a \compl \varepsilon) (x^!) = \ic(\dern)(x^!) = \dern \cdot x^!
  = \tensPow x n = \dern_a(x^{!_a}) \]
  and thus by joint monicity of the $\dern_a$, we get that 
  $\varepsilon (x^!) = x^{!_a}$. In particular, 
  $(\varepsilon \compl \varphi) (x^{\bang_a}) = x^{\bang_a}$
  and thus $\varepsilon \compl \varphi = \id_{\bang_a \ic(X)}$ by characterization
  of analytic morphisms of integrable cones.
  Furthermore,
  \[ \varphi \compl \varepsilon \sumsub 
    \sum_{n \in \N} \ic(\homln) \compl \dern_a \compl \varepsilon 
    = \sum_{n \in \N} \ic(\homln \compl \dern)
    = \ic\big(\sum_{n \in \N} (\homln \compl \dern)\big) \] 
  and thus $\varphi \compl \varepsilon = \id_{\ic(\bang X)}$ by \cref{prop:web-taylor}. 
  This concludes our proof.
\end{proof}

\clearpage

\section*{Figure}

\begin{figure}[h!]
  \begin{align*}
    \intertext{Monoidal structure: $\smone = (\set{*}, \biorth{\set{e_*}})$ and
    for all $s \in \points {(X_1 \linarrow Y_1)}$ and 
    $s' \in \points{(X_2 \linarrow Y_2)}$, 
    the tensor $s \sm s' \in \vrigpos{X_1 \sm X_2 \linarrow Y_1 \sm Y_2}$ 
    is defined by $(s \sm s')_{(a, a'), (b, b')} = s_{a, b} s'_{a', b'}$ 
    so that $(s \sm s') \cdot (x \sm x') = (s \cdot x) \sm (s' \cdot x')$}
    \smunitL \in \vrigpos{1 \sm X \linarrow X} 
    && \smunitL_{(*, a), a'} &= \kronecker a {a'} 
    & \smunitL \cdot (r \sm x) &= r x \\
    \smunitR \in \vrigpos{X \sm 1 \linarrow X} 
    && \smunitR_{(a, *), a'} &= \kronecker a {a'} 
    & \smunitR \cdot (x \sm r) &= r x \\
    \smassoc \in \vrigpos{(X \sm Y) \sm Z \linarrow X \sm (Y \sm Z)} 
    && \hspace{-0.5em} \smassoc_{((a, b), c), (a', (b', c'))} 
    &= \kronecker a {a'} \kronecker b {b'} \kronecker c {c'} \hspace{-0.5em}
    & \smassoc \cdot ((x \sm y) \sm z) &= x \sm (y \sm z) \\ 
    \smsym \in \vrigpos{X \sm Y \linarrow Y \sm X} 
    && \smsym_{(a, b), (b', a')} &= \kronecker a {a'} \kronecker b {b'}
    & \smsym \cdot (x \sm y) &= y \sm x
    \intertext{Closed structure: for all $s \in \points{(X \sm Y \linarrow Z)}$}
    \ev \in \vrigpos{((X \linarrow Y) \sm X) \linarrow Y} 
    && \ev_{((a, b), a'), b'} &= \kronecker a {a'} \kronecker b {b'} 
    & \ev \cdot (s \sm x) &= s \cdot x  \\ 
    \cur(s) \in \vrigpos{X \linarrow (Y \linarrow Z)}
    && \cur(s)_{a, (b, c)} &= s_{(a, b), c} 
    & (\cur(s) \cdot x) \cdot y &= s \cdot (x \sm y)
    \intertext{Exponential: for all $s \in \points{(X \linarrow Y)}$}
    \bang s \in \vrigpos{\bang X \linarrow \bang Y} 
    && (\bang s)_{m, [b_1, \ldots, b_n]} 
    &= \smashoperator{\sum_{\twolines{a_1, \ldots, a_n \in \web X}
      {\text{s.t. } m = [a_1, \ldots, a_n]}}}
      s_{a_1, b_1} \cdots s_{a_n, b_n} \hspace{-5em}
    & \bang s \cdot \prom{x} &= \prom{(s \cdot x)} \\ 
    \der \in \vrigpos{\bang X \linarrow X} 
    && \der_{m, a} &= \kronecker a {[a]} 
    & \der \cdot \prom{x} &= x \\ 
    \dig \in \vrigpos{\bang \bang X \linarrow \bang X} 
    && \hspace{-5em} \dig_{[m_1, \ldots, m_k], m} 
    &= \kronecker{m}{m_1 + \cdots + m_n}  \hspace{-5em}
    & \dig \cdot \prom{(\prom x)} &= \prom x
    \intertext{Seely isomorphisms: Define $k \cdot [a_1, \ldots, a_n]
    = [(k, a_1), \ldots, (k, a_n)]$. Observe that
    every $m \in \web{\bang{(X \with Y)}}$ can be written 
    uniquely as $m = 1 \cdot m_1 + 2 \cdot m_2$ with 
    $m_1 \in \web{\bang X}$ and $m_2 \in \web{\bang Y}$
    (even when taking into account that $\web{\bang X}$ is not the 
    set of all multisets in general). 
    Furthermore, recall that $\top = (\emptyset, \set{0})$
    so $\bang{\top} = \left(\set{[]}, \biorth{\set{\prom 0}}\right) 
    = \left(\set{[]}, \biorth{\set{e_{[]}}}\right)$.}
    \seelyzero \in \vrigpos{1 \linarrow \bang \top} 
    && \seelyzero_{*, []} &= 1 
    & \seelyzero \cdot r &= r \\
    (\seelyzero)^{-1} \in \vrigpos{\bang \top \linarrow 1} 
    && (\seelyzero)^{-1}_{[], *} &= 1 
    & (\seelyzero)^{-1} \cdot r &= r \\
    \seelytwo \in \vrigpos{(\bang X \sm \bang Y) \linarrow \bang(X \with Y)} 
    && \hspace{-5em} \seelytwo_{(m_1, m_2), m} 
    &= \kronecker {m} {1 \cdot m_1 + 2 \cdot m_2} \hspace{-5em}
    & \seelytwo \cdot (\prom{x} \sm \prom{y}) &= \prom{\prodPair{x}{y}} \\
    \hspace{-10em}(\seelytwo)^{-1} \in \vrigpos{\bang(X \with Y) \linarrow (\bang X \sm \bang Y)} 
    && \hspace{-5em} (\seelytwo)^{-1}_{m, (m_1, m_2)} 
    &= \kronecker {m} {1 \cdot m_1 + 2 \cdot m_2} \hspace{-5em}
    & (\seelytwo)^{-1} \cdot \prom{\prodPair x y} &= 
    \prom x \sm \prom y \\
  \end{align*}
  \caption{LL structure of $\WEBPOS$}
  \label{fig:web-ll}
\end{figure}

\end{document}